\documentclass[conference]{IEEEtran}
\IEEEoverridecommandlockouts
\usepackage[english]{babel}
\usepackage[shrink=20,final]{microtype}
\usepackage[immediate]{silence}
\usepackage{fancyhdr} 
\usepackage[acronym, nonumberlist]{glossaries}
    \makeglossaries

\usepackage{soul} 
\usepackage{graphicx} 
\graphicspath{ {./} } 
\usepackage[hyphens]{url} 
\RequirePackage{array} 
\usepackage{makecell} 
\usepackage[breaklinks]{hyperref} 
\usepackage{textcomp} 
\usepackage{verbatim} 
\usepackage{xcolor} 
\usepackage{array}
\usepackage{booktabs}
\usepackage{ragged2e}
\usepackage{tabularx}
\usepackage[normalem]{ulem}
\usepackage{multirow}
\usepackage{tcolorbox}
\tcbuselibrary{skins,breakable}
\usepackage{tikz} 
\usepackage{tabularray}
\usepackage{etoolbox}
\makeatletter
\patchcmd{\@makecaption}
    {\\{\normalfont\footnotesize\scshape #2}}
    {:\nobreakspace{\normalfont\footnotesize\scshape #2}}
    {}{\PackageWarning{preamble}{caption patch failed}}
\makeatother
\usepackage{cleveref}

\newcommand{\bbcircle}[1]{%
  \tikz[baseline=(char.base)]{
    \node[
      circle,
      fill=black,
      text=white,
      inner sep=0.4pt,
      minimum size=1.2em
    ] (char) {\small\bfseries #1};
  }%
}

\usepackage{etoolbox}
\makeatletter
\patchcmd{\subsection}
{\normalfont\normalsize\itshape}
{\normalfont\normalsize\itshape\bfseries}
{}{}
\patchcmd{\subsubsection}
{\normalfont\normalsize\itshape}
{\normalfont\normalsize\itshape\bfseries}
{}{}
\patchcmd{\subsubsection}
{\parindent}
{0pt}
{}{}
\makeatother

\newcolumntype{C}[1]{>{\centering\arraybackslash}p{#1}}
\newcolumntype{Y}{>{\RaggedRight\arraybackslash}X}
\newcolumntype{L}[1]{>`{\RaggedRight\arraybackslash}p{#1}}

\newcommand{\researchobjective}[1]{%
    \begin{tcolorbox}[
        enhanced,
        breakable,
        colback=gray!15,
        colframe=gray!15,
        colupper=black,
        left=5pt,
        right=5pt,
        top=5pt,
        bottom=5pt,
        sharp corners
    ]
        \noindent\textbf{Research objectives:} #1
    \end{tcolorbox}%
}

\newcommand{\thrust}[2][0.4em]{\par\vspace{#1}\noindent\textbf{{#2}}\hspace{0.5mm}}

\newcommand{\nipit}[1]{\vspace{1ex}\noindent{\textbf{\textit{#1}}}}
\newcommand{\ipit}[1]{\vspace{1ex}\noindent{{\textit{#1}}}}

\title{Security Reference Architecture of a Quantum-Centric Supercomputing System}

\author{
\IEEEauthorblockN{
Frederico Araujo, Jonathan Bootle, Beat Buesser, Phillip Gajland,
Hani Jamjoom, \\ 
Michael V. Le, Ian Molloy, Wojciech Ozga, Elaine Palmer, Marc Stoecklin, \\
Jerry M.~Chow, Alessandro Curioni, Priya Nagpurkar and Josyula R.~Rao\IEEEauthorrefmark{1}}
\IEEEauthorblockA{\\
IBM Research}
\thanks{\IEEEauthorrefmark{1}Contact information: Josyula R. Rao, jrrao@us.ibm.com, 1BM Thomas J. Watson Research Center, 1101 Kitchawan Road, Yorktown Heights, NY 10598.}
}

\date{December 22, 2026}

\begin{document}

\maketitle

\newacronym{ai}{AI}{artificial intelligence}
\newacronym{aiu}{AIU} {artificial intelligence unit}
\newacronym{amsc}{AmSC} {American Science Cloud}
\newacronym{assp}{ASSP}{American Science and Security Platform}

\newacronym{cde}{CDE} {Confidential Code and Data Encapsulation}
\newacronym{ceu}{CEU}{Confidential Encapsulation Unit}
\newacronym{ca}{CA}{certificate authority}
\newacronym{cc}{CC} {Common Criteria}
\newacronym{cpu}{CPU} {central processing unit}
\newacronym{cuda}{CUDA} {Compute Unified Device Architecture}

\newacronym{doe}{DOE} {Department of Energy}

\newacronym{esnet}{ESnet}{Energy Sciences Network}
\newacronym{ewf}{EWF}{embedded wave function}
\newacronym{e2e}{E2E}{end-to-end}
\newacronym{eosc}{EOSC}{European Open Science Cloud}
\newacronym{eurohpcju}{EuroHPC JU}{European High Performance Computing Joint Undertaking}
\newacronym{extsqd}{ext-SQD}{extended sample-based quantum diagonalization}

\newacronym{fips}{FIPS}{Federal Information Processing Standards}
\newacronym{ftqc}{FTQC}{fault-tolerant quantum computer}

\newacronym{gpu}{GPU} {graphics processing unit}

\newacronym{hbm}{HBM} {high bandwidth memory}
\newacronym{hpc}{HPC} {high-performance computing}
\newacronym{hsm}{HSM} {hardware security module}

\newacronym{iri}{IRI} {Integrated Research Infrastructure}
\newacronym{iro}{IRO}{Infrastructure Resource Orchestration}
\newacronym{iscm}{ISCM} {information security continuous monitoring}
\newacronym{ip}{IP}{intellectual property}

\newacronym{llm}{LLM}{large language model}
\newacronym{lucj}{LUCJ}{local unitary cluster Jastrow}

\newacronym{mnpi}{MNPI}{material non-public information}
\newacronym{modcon}{ModCon}{Transformational AI Models Consortium}
\newacronym{mtls}{mTLS}{mutual Transport Layer Security}

\newacronym{nist}{NIST} {National Institute of Standards and Technology}

\newacronym {ornl}{ORNL} {Oak Ridge National Laboratory}
\newacronym{qrmi}{QRMI}{quantum resource management interface}
\newacronym{RoT}{RoT}{root of trust}
\newacronym {rte}{RTE} {room temperature electronics}

\newacronym{tcb}{TCB}{trusted computing base}
\newacronym{tdisp}{TDISP}{TEE Device Interface Security Protocol}

\newacronym{tee}{TEE}{trusted execution environment}

\newacronym{puf}{PUF}{physical unclonable function}
\newacronym[longplural={proofs of quantumness}]{PoQ}{PoQ}{proof of quantumness}

\newacronym{qcsc}{QCSC} {quantum-centric supercomputing}
\newacronym{qec}{QEC}{quantum error correction}
\newacronym{qpu}{QPU} {quantum processing unit}
\newacronym{qubo}{QUBO}{quadratic unconstrained binary optimization}

\newacronym{sbom}{SBOM}{software bill of materials}
\newacronym{sqd}{SQD}{sample-based quantum diagonalization}

\newacronym{tls}{TLS}{Transport Layer Security}
\newacronym{tpu}{TPU} {tensor processing unit}

\newacronym{vo}{VO}{virtual organization}

\begin{abstract}
Quantum-centric supercomputing (QCSC) combines classical and quantum compute resources in scientific workflows increasingly shaped by autonomous agents and cross-organizational collaboration. Securing these workflows requires governing agent authority, preserving stakeholder restrictions on shared assets and assuring execution across computational and physical-control boundaries. We present a security reference architecture grounded in a representative quantum workload simulation. We develop a threat model and derive security requirements guided by established protection principles. The architecture combines negotiated stakeholder policies, attestation-gated asset release, and auditable provenance with controls for agent governance and hybrid execution assurance. We outline a research agenda for realizing these protections and examine their applicability to federated scientific infrastructure such as the DOE Genesis Mission.
\end{abstract}
\section{Introduction}

Quantum computing has progressed from isolated demonstrations to studies of complex problems in chemistry~\cite{das2026moltensalts, merz2026crossing, lin2026tailored}, materials science~\cite{gujarati2023quantum}, and finance~\cite{ciceri2025finance}. Further progress remains constrained by limited qubit counts, noise, scarce quantum-algorithmic expertise, and the complexity of designing and executing hybrid quantum--classical computations.
\Gls{qcsc} addresses these challenges by integrating classical high-performance computing and quantum processing into a single hybrid platform~\cite{seelam2026ref}.

\begin{figure*}[t]
  \centering
  \includegraphics[width=\textwidth]{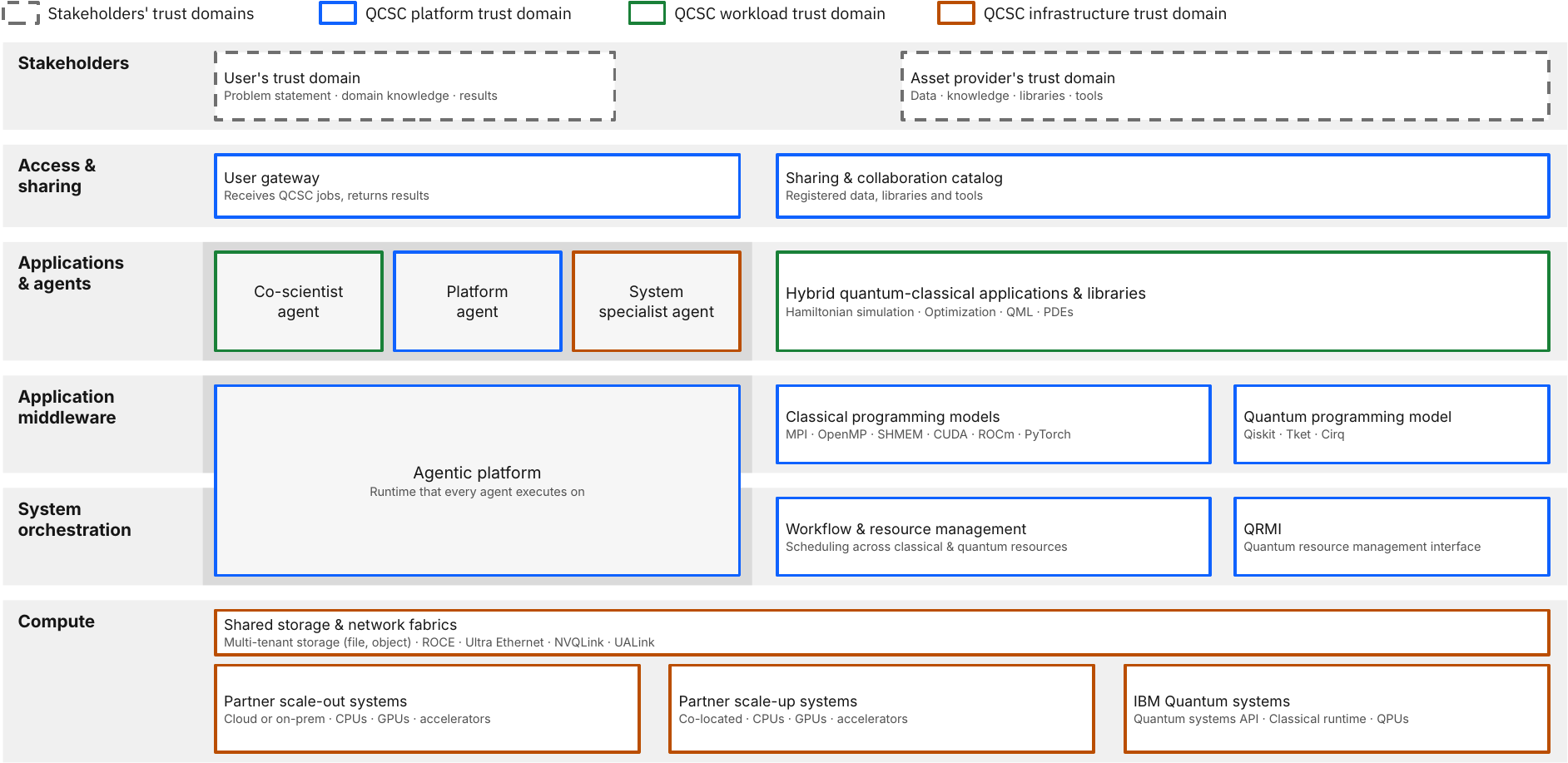}
  \caption{QCSC reference architecture augmented with agents, data sharing and research at scale.}
  \label{fig:qcsc-arch-0}
\end{figure*}

We expect \gls{qcsc} platforms to evolve further through two developments intended to improve productivity and accelerate algorithmic exploration: \emph{agentic automation} and \emph{large-scale research collaboration and data sharing} (\autoref{fig:qcsc-arch-0}).
As agents gain authority to construct and execute workloads, and collaborations combine assets and resources across organizational boundaries, security controls must govern autonomous actions and preserve stakeholder restrictions throughout execution.
Together with the assurance challenges of \emph{hybrid quantum--classical execution}, these developments motivate a security reference architecture spanning all three modalities.

\thrust{AI agents as first-class principals.} 
Agentic automation can reduce the expertise and engineering effort required to develop and execute quantum--classical workloads.
Agents can discover resources, orchestrate workflows, and generate and refine quantum circuits. They are expected to manage platform operations, schedule workloads, and improve utilization of scarce resources such as \glspl{qpu}. These roles give agents authority over sensitive assets and infrastructure, making them security principals whose identities, permissions, and actions require governance. Their speed and volume of activity require runtime enforcement and audit mechanisms that can operate beyond the scale of manual review.

\thrust{Data sharing and research at scale.}
Sharing across organizations enables researchers to combine the data, algorithms, tools, and computing resources needed to solve complex problems. The U.S. \gls{doe}'s Genesis Mission illustrates this ambition, aiming to connect supercomputers, AI systems, quantum systems, and scientific instruments across a broad research ecosystem~\cite{DOEPress2025}. Such collaboration requires assurance that stakeholder restrictions on asset use and disclosure remain enforceable across organizational and physical boundaries, while infrastructure is protected from misuse.

\thrust{Hybrid quantum--classical execution.}
\Gls{qcsc} integrates \gls{hpc} and \glspl{qpu} into a hybrid platform. Quantum measurements sample from a probability distribution: even without noise, useful results often require aggregating repeated executions (shots) to estimate distributions or observables. Scientific results therefore depend on classical processing, quantum measurement statistics, and the correct operation of control infrastructure sensitive to physical conditions. Security assurance must cover these components and their interactions, including the integrity of control operations and the calibration and environmental conditions under which results are produced. This requirement applies within and across administrative domains.

\vspace{1ex}
These developments expand \gls{qcsc}'s attack surface and complicate enforcement of stakeholder policies and regulatory constraints. Existing HPC and cloud security mechanisms provide a foundation~\cite{NIST800233}, but must be extended and coordinated to address these combined demands.
The challenge is to preserve stakeholder guarantees across autonomous actions, organizational boundaries, and heterogeneous execution environments. Gaps in these protections can expose sensitive assets, corrupt scientific results, and disrupt infrastructure, with potential consequences for human safety and national security.

\thrust{Contributions.} 
This paper presents a security reference architecture for \gls{qcsc} and makes four primary contributions.
First, it uses a \gls{qcsc} workload to characterize the three security shifts and their implications (\S\ref{sec:workloads}).
Second, it develops a threat model (\S\ref{sec:risk-threat-model}) and derives security requirements guided by the Saltzer--Schroeder principles \cite{saltzer1975protection} (\S\ref{sec:security-requirements}). Third, it introduces \gls{cde} as an abstraction for negotiating, enforcing, and auditing stakeholder requirements across trust domains, and integrates it with agent governance and hybrid quantum--classical security controls in the architecture (\S\ref{sec:arch-overview}).
Fourth, it develops a research agenda for realizing and assuring this architecture (\S\ref{sec:research-agenda}) and examines its applicability to the \gls{doe} Genesis Mission (\S\ref{sec:genesis}). 

\section{Security Challenges of QCSC Workloads}
\label{sec:workloads}

This section examines three security challenges in \gls{qcsc} workloads: governing agent authority, protecting assets shared across stakeholder boundaries, and assuring hybrid computation and device control. Using Molten Salts and its envisioned extensions as an illustrative quantum workload, we motivate the threat model developed in the following section.

\subsection{Molten Salts as an Exemplar Workload}
\label{sec:molten-salts}

We use one scientific workload as a running example, supplemented by examples from government, finance, and healthcare that expose additional security requirements. In 2026, researchers from Oak Ridge National Laboratory (ORNL), Cleveland Clinic, and IBM modeled tritium binding in FLiBe, a molten salt of lithium fluoride and beryllium fluoride~\cite{das2026moltensalts}. The study examined nine configurations using clusters containing 21--23 atoms, advancing efforts to predict tritium behavior in fusion reactor breeding blankets. An \gls{ewf} method partitioned the calculation into atom-centered fragments. Classical solvers handled smaller fragments, while larger fragments were treated using an \gls{extsqd} approach, combining quantum sampling with classical diagonalization. Classical systems then reconstructed the overall energies. The computed fragment energies closely agreed with full configuration interaction benchmarks. We refer to this workload as \emph{Molten Salts}.

The demonstration contributes to a broader Genesis Mission effort involving seven DOE national laboratories, four universities, three industry partners, and Cleveland Clinic.
The envisioned discovery loop combines AI-driven candidate selection, classical screening and simulation, and quantum calculations of tritium-binding chemistry, with results informing subsequent candidates~\cite{das2026moltensalts,WhiteHouse2026}.
Extending Molten Salts into such a loop motivates the three security shifts examined below: (A) agents construct and orchestrate workloads, (B) independently governed organizations share assets and resources, and (C) scientific results depend on classical, quantum, and cyber-physical execution. Our analysis considers this extension, including settings with limited trust among participants.

\subsection{AI Agents as First-Class Principals}
\label{subsec:agents}

In the demonstrated Molten Salts workflow, human researchers select the systems and configurations, configure the EWF decomposition and fragment solvers, and prepare the code and quantum circuits~\cite{das2026moltensalts}. The scientific choices and execution plan are largely established before execution, providing opportunities for review.

For our security analysis, we consider an agentic extension of this workflow, motivated by the roadmap toward tighter classical--quantum integration~\cite{DOEStellarAI2026}. An agent interprets the researcher's objective, reviews relevant scientific material, identifies datasets and compute resources, negotiates access under stakeholder constraints, and orchestrates execution. It adapts the campaign as results arrive and records its actions for audit. This extension goes beyond the demonstrated workload: agents make decisions during execution that affect which assets are accessed, which resources are used, and which computations are performed. They therefore act as security principals whose authority must be explicitly bounded and whose actions must be mediated and auditable.

\thrust{Types of Agents.} 
We distinguish three agent types by their roles, authority, and execution environments shown in \autoref{fig:qcsc-arch-0}.
Each requires different safeguards for the assets it can access and the failures it can cause.

\nipit{Co-scientist agents} originate in a tenant's trust domain and develop and execute scientific workloads under granted authority. In the envisioned Molten Salts extension, an agent constructs a workflow across \gls{hpc} and \gls{qpu} resources, selects fragment solvers, and generates circuits as intermediate results arrive. The generated artifacts may include circuits based on the local unitary cluster Jastrow (LUCJ) ansatz used in the demonstrated calculation~\cite{das2026moltensalts}.
Although these agents lack platform administrative privileges, they can access sensitive scientific assets and consume substantial resources. Risks include data exfiltration, resource abuse, unsafe device use, and violations of dual-use or export-control restrictions. Contracts must bound their permitted assets, goals, and resource use, with renewed authorization when their scope expands.

\nipit{Platform agents} originate in the operator's trust domain and manage infrastructure rather than conduct scientific computations. They monitor, maintain, patch, and schedule resources; triage incidents across HPC, QPU, and cyber-physical telemetry; and assess submitted circuits and pulse schedules for potential hardware harm or policy violations. They can also correlate activity across workloads to identify misuse that individual admission checks miss and trigger quarantine or credential revocation. Their administrative authority must not imply permission to read tenant data. Because compromise can affect multiple tenants, these agents require narrowly scoped management interfaces, bounded action sets, signed action and rollback records, and human escalation for disruptive operations.
Containment and revocation must remain enforceable independently of the agents.

\nipit{System agents} operate within the device runtime, supporting syndrome decoding, error mitigation, and calibration.
They process measurement streams and adapt to changing device conditions under task-specific accuracy and latency constraints.
Their authority may include access to calibration state, syndrome streams, and pulse-level controls. Compromise can corrupt device operation and invalidate scientific results, potentially requiring affected computations to be repeated. These agents require attested model versions, independent checks against operational limits, and revocation procedures that invalidate affected control and calibration state.

\subsection{Data Sharing and Research at Scale}
\label{subsec:sharing}

Molten Salts illustrates the collaboration envisioned within the Genesis Mission~\cite{das2026moltensalts}. Such workflows can expose sensitive assets across organizational and physical boundaries: circuits and parameters, calibration data and telemetry, intermediate results, and optimization histories that reveal the search process. FLiBe's relevance to tritium breeding also motivates attention to dual-use risks and applicable export controls~\cite{EAR2023}.

Agentic orchestration compounds the challenge by dynamically combining assets and selecting resources across trust domains.
An investigator may specify an objective, while the platform assembles a campaign using a classical optimizer from one institution, quantum services from another, accelerators from a third, and datasets from several more. These contributors may cooperate on the campaign while retaining competing institutional or commercial interests. The Genesis Mission anticipates collaboration among government, academia, and industry while requiring protection of sensitive assets and \gls{ip}~\cite{whitehouse2025genesis,WhiteHouse2026}.
A financial workflow could similarly involve a bank, a quantum hardware provider, and a governing authority with different rights to inputs, results, and audit evidence.

Securing such collaboration requires both enforceable agreements and verifiable execution records. Before assets or resources are used, participating stakeholders must agree on permitted combinations, execution environments, derived uses, disclosure, and applicable residency and export-control constraints.
An agent may coordinate this negotiation, but authorization must come from the relevant stakeholders, and the resulting terms must govern execution. Tamper-evident records must link asset uses, derived artifacts, and policy decisions so that authorized reviewers can investigate whether licensing terms, access restrictions, and combination rules were respected. Runtime controls constrain execution; audit evidence supports subsequent investigation and accountability.

\subsection{Hybrid Quantum--Classical Execution}
\label{subsec:hybrid}

Hybrid quantum--classical execution requires assurance across classical computation, quantum measurement, and physical device control. Emerging hybrid quantum--classical workloads exhibit four common workflow patterns (Appendix~\S\ref{sec:patterns}): open loop, closed-loop, parallel, and distributed. All four patterns share fundamental security challenges as discussed below.

In Molten Salts, individual SQD calculations follow an open-loop quantum–-classical workflow, while multiple fragment calculations can execute in parallel. Classical systems prepare fragments and reconstruct energies, while quantum sampling contributes to fragment solutions. Pulse electronics, cryogenics, and timing hardware support quantum execution under operating conditions that affect the measurements. Assuring the validity of a scientific result therefore requires evidence about both the computations performed and the device conditions under which they ran. For results estimated from repeated measurements, verification must account for sampling uncertainty, noise, and application-specific accuracy criteria rather than require identical outputs on repetition.

These assurance dependencies arise within a single installation and become even more complex across independently administered resources. Related protein-simulation work illustrates the distributed quantum--classical workflow: calculations involving complexes of up to 12,635 atoms used two IBM Quantum Heron processors and the Fugaku and Miyabi-G supercomputers, drawing on resources in the United States and Japan~\cite{protein2025}.
In such deployments, a workflow can cross organizational and jurisdictional boundaries. Each stage needs evidence that its inputs originate from authorized sources and that the producing components satisfy the required security and operational conditions.

More tightly integrated architectures may place AI components within the device's trusted control path. The Genesis Mission agenda anticipates AI-assisted real-time noise mitigation, adaptive error detection and correction, and system optimization~\cite{doe2026genesischallenges}. Components performing these functions may access measurement streams, calibration settings, and control operations. Their compromise can alter device behavior and invalidate computations, making their integrity, authority, and timing behavior part of the platform's security obligations.

The platform must therefore authenticate participating services and devices, protect control operations and inter-stage communication, and assess component integrity and operational state using attestation and monitoring evidence. For quantum and cyber-physical components, the coverage, freshness, and interpretation of this evidence remain research challenges. Execution records must link input assets, generated code and circuits, resource assignments, device configurations and conditions, and results. Together, these controls and records support assurance across the workflow, while scientific validation evaluates whether the resulting estimates meet the application's acceptance criteria.
\section{Threat Model}
\label{sec:security-scope}
\label{sec:risk-threat-model}

The sensitivity of data processed by QCSC systems, combined with their computational capabilities, introduces significant security risks. A QCSC system may process confidential, proprietary, or export-controlled data, models, and code. These resources could be exfiltrated or leaked to unauthorized parties, breaching confidentiality and violating laws and regulations, such as HIPAA and GDPR.

The data may also be poisoned or manipulated, resulting in significant downstream harms: breaching the integrity of the data and corrupting scientific experiments, invalidating the scientific process, and wasting significant and costly compute resources.

A QCSC system also represents a step function in the computational capabilities for high-risk areas, especially chemical, biological, radiological, nuclear, and explosives (CBRNE) as well as cyber security (e.g., cryptanalysis). Misuse by unauthorized parties could have far-reaching consequences.

\begin{figure*}[t]
  \centering
  \includegraphics[width=\textwidth]{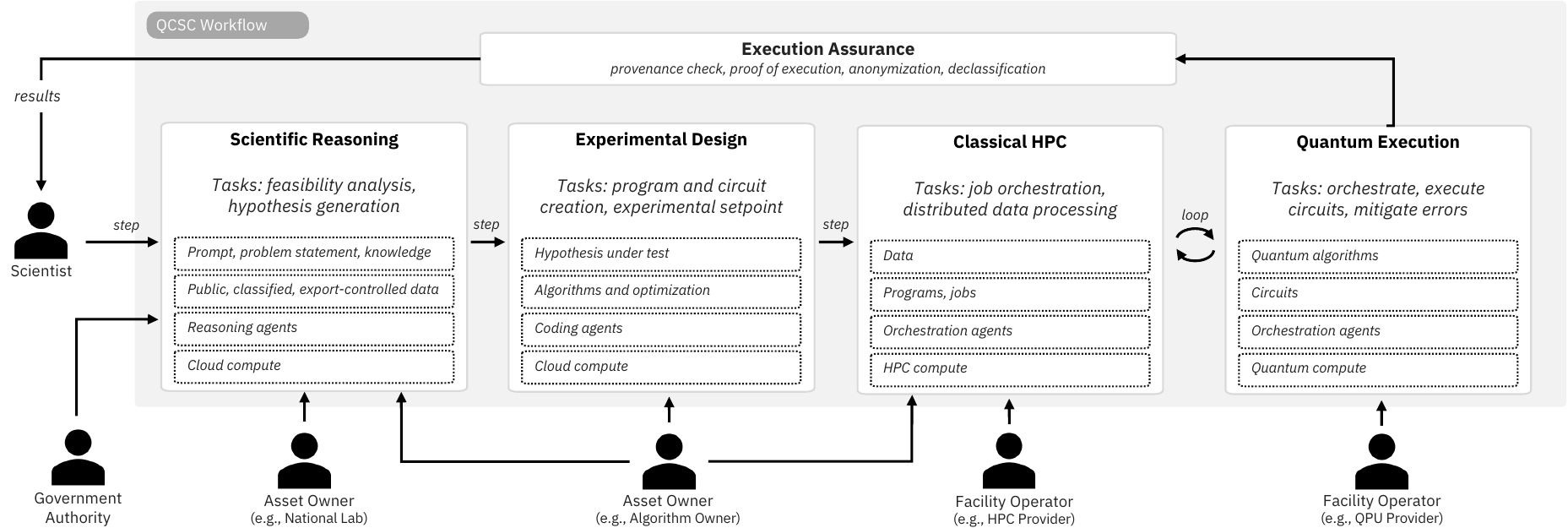}
  \caption{
        Example QCSC workflow in which several stakeholders contribute assets and resources.
  }
  \label{fig:qcsc_workflow}
\end{figure*}

\subsection{Stakeholders, assets, and guarantees} 
\autoref{fig:qcsc_workflow} illustrates how stakeholders from multiple organizations contribute \textit{assets} to jointly conduct complex QCSC experiments, including those addressing the Genesis Challenges~\cite{WhiteHouse2026}. In this workflow,
the \textit{requester} sets the objective, supplies initial inputs, and receives the results. \textit{Asset owners}, such as national laboratories and algorithm owners, contribute protected data, models, agents, tools, or circuits. \textit{Facility operators}, including HPC and quantum providers, supply computing 
and network resources, while the \textit{governing authority} sets constraints on execution location, purpose, and disclosure.
 
QCSC stakeholders hold high-value assets whose protection and use may be subject to legal or security constraints.
For example, in the Genesis Mission, national laboratories may hold scientific data that is classified or export-controlled for national security reasons~\cite{whitehouse2025genesis}.
AI models may pose risks to public safety~\cite{anthropic2026advanced}, and quantum computers
may threaten national security if used to break cryptography.
In the financial sector, customer data is subject to privacy regulations~\cite{gdpr2016}. Combining or transforming these assets can create new assets with shared ownership and inherited sensitivity, such as agent-generated execution plans derived from export-controlled research results or intermediate artifacts containing circuits that encode proprietary parameterizations.
Audit logs can reveal steps in proprietary processes, confidential credentials from multiple organizations, and other sensitive information. 

Before sharing their assets, stakeholders therefore seek guarantees that the workflow will meet their individual \textit{security requirements}. These requirements differ by stakeholder role and are expressed in and enforced by policies. A policy defines the controls enforced within a \textit{trust domain}, including controls on access, use, and distribution. When an asset crosses from one trust domain to another, those controls must be enforced in the receiving domain.

The \mbox{\textit{requester}} expects that all inputs, including objectives, custom data and code, and all results are protected from unauthorized disclosure or modification. Because
intermediate quantum results are probabilistic, the requester may 
also seek proofs of result correctness or evidence that the computation ran on a calibrated quantum system. 
The \textit{asset owner} expects confidentiality
protections of contributed \gls{ip}, such as information and knowledge assets, AI models, and tooling, and requires 
an accurate accounting of its use. The \textit{facility operator}
prioritizes the availability of computing resources and cyber-physical systems, including HPC clusters, quantum computers, autonomous labs, and robotic systems. Finally, the \textit{governing authority} requires that workloads respect the constraints on assets under its oversight: execution must remain within permitted locations, export-control requirements must be enforced, and prohibited uses, such as unauthorized cryptanalysis, must be prevented\footnote{For example, the Genesis Mission requires that such asset protections are ``compliant with classification, privacy, and export-control requirements, as well as other applicable laws''~\cite{whitehouse2025genesis}.}.

\subsection{Adversaries}
Three properties of QCSC workflows create opportunities for attacks and make attacks harder to detect. First, AI-based automation generates plans, code, and tool calls whose behavior may be misaligned or adversarially controlled through manipulated inputs or dependencies. Second, workflows dynamically compose assets and execute on resources controlled by mutually distrusting stakeholders, exposing participants to contributions and infrastructure they do not control. Third, probabilistic outcomes and fragile quantum states make it difficult to distinguish expected variability and ordinary errors from adversarial manipulation.

We classify adversaries by the access they use to influence the QCSC system: \emph{requester}, \emph{contributor}, \emph{operator}, and \emph{physical}. These categories are not mutually exclusive: a single adversary may assume multiple roles, and several adversaries may collude to combine their access and privileges. Given QCSC's strategic importance to science and technology, our threat model includes nation-state actors who may assume any of these roles.

A \textit{requester adversary} submits workflows through an authorized interface. Examples include malicious users and co-tenants with submission privileges, as well as compromised agents with delegated submission authority. Such an adversary may infer classified information from intermediate results, misuse export-controlled AI models, monopolize HPC or quantum resources to deny service to others, or submit circuits for unauthorized workloads.

A \textit{contributor adversary} supplies documents, datasets, models, or tools consumed by other stakeholders. Malicious contributions can compromise workflow accuracy or availability and redirect computation from its intended purpose, including through indirect prompt injection into the agents' context window.
For example, fabricated scientific findings may mislead an agent's reasoning, while a malicious coding model may generate code that compromises connected cyber-physical systems, such as autonomous laboratories.
Colluding adversaries may use poisoned data or models to steer agents toward vulnerable execution environments or encode export-controlled information in intermediate results.

An \textit{operator adversary}, such as a malicious administrator or compromised platform or system agent, has privileged access to internal components and networks. Depending on its privileges, it can tamper with software or firmware, execute arbitrary processes, and inspect network traffic, memory, and storage.
It may also manipulate quantum calibration procedures or inspect intermediate results, quantum error-correction records, and agent execution traces.

A \textit{physical adversary} has physical access to the computing infrastructure or can influence its environment. 
It may disrupt availability by shutting down systems, steal equipment containing protected assets, or compromise hardware integrity during maintenance. Where environmental isolation is insufficient, a nearby adversary may attempt to degrade quantum computation by inducing disturbances such as vibrations. 
Limited QPU capacity can amplify the impact of even localized disruptions leading to a denial of service.

\subsection{Trust Domains and Assumptions}

\thrust[0pt]{Trust domains.}
\autoref{fig:qcsc-arch-0} distinguishes four domain categories.
\emph{Stakeholder domains} govern contributed assets and their permitted use. \emph{Workload domains} contain co-scientist agents and scientific applications operating under scoped authority. \emph{Platform domains} provide access, sharing, agent runtimes, and orchestration; platform agents exercise scoped administrative authority delegated by the platform operator.
\emph{Infrastructure domains} encompass classical and quantum systems, storage, networks, device controls, and system agents.
These logical boundaries may exist within a single organization or span multiple operators. Consequently, shared infrastructure or runtimes do not merge the domains' authorities or grant access across their boundaries.

\thrust{Assumptions and limitations.}
We assume secure cryptography, protected trust-anchor keys, and correct identity provisioning by stakeholder-approved authorities, including bindings among principals, devices, credentials, and organizational roles. Stakeholders also trust endorsement and reference-manifest providers and the processes approving execution baselines.

Catalogue registration establishes authenticated provenance and metadata bindings, but does not establish that an asset is benign or authorized for a given use. Admission requires validating contracts, asset identities, and evidence against stakeholder-approved authorities and policies. Catalogue functions that authorize access or execution enter the trusted computing base.

Guarantees depend on the integrity of applicable reference monitors, evidence verifiers, contract-validation and asset-release services, and their protection mechanisms. Compromise of a trusted issuer, approved baseline, or enforcement component can invalidate dependent guarantees. Each deployment must identify these dependencies and the protections that remain effective against operator and physical adversaries.
 
\section{QCSC Security Requirements}
\label{sec:security-requirements}

\begin{table*}[t]
\caption{Security Principles and Capabilities}
\label{tab:principles_capabilities}
\centering
\footnotesize
\setlength{\tabcolsep}{3pt}
\renewcommand{\arraystretch}{1.25}


\begin{tabularx}{\textwidth}{
  >{\bfseries\RaggedRight\arraybackslash}p{0.23\textwidth}
  >{\RaggedRight\arraybackslash}X
}

\toprule
\textbf{Principles} & \textbf{Capabilities} \\
\midrule

Open design
&
Protection mechanisms and evidence-verification procedures are inspectable.

Identity, attestation, and provenance claims can be independently checked.
\\
\midrule

Least privilege
&
Delegated authority is bounded by task, purpose, resources, and lifetime.

Scientific, administrative, and device-control functions receive separately scoped privileges.
\\
\midrule

Fail-safe defaults
&
Asset release requires valid evidence that execution conditions satisfy policy.

Missing, expired, revoked, or invalid evidence blocks dependent actions.
\\
\midrule

Least common mechanism,  

Separation of privilege
&
Shared state and dependencies are minimized, with isolation between workloads and management functions.

Policy-designated actions require concurrence from independent authorities.
\\
\midrule

Complete mediation
&
Agent actions, asset accesses, tool calls, and workload operations undergo non-bypassable authorization checks.

Cross-domain transfers enforce applicable access and disclosure policies.
\\
\midrule

Complete mediation in time
&
Evidence freshness and authorization validity are checked throughout execution.

Changes in scope, posture, or dependencies trigger re-verification and, where required, renegotiation.
\\
\midrule

Reconcilable authority
&
Stakeholder requirements are reconciled into a jointly signed, enforceable contract.

Stakeholders can verify the binding between agreed terms and enforced policy.
\\
\midrule

Accountable derivation
&
Results are bound to authenticated principals, input assets, governing contracts, and recorded execution conditions.

Authenticated, tamper-evident records support verification of execution and disclosure decisions.
\\
\bottomrule
\end{tabularx}
\end{table*}

We use the security principles of Saltzer and Schroeder~\cite{saltzer1975protection} to guide the derivation of QCSC security requirements. We apply these principles to a setting in which agents dynamically construct and delegate workloads, assets and policies compose across organizational boundaries, and classical, quantum, and physical-control components jointly determine results.
\autoref{tab:principles_capabilities} maps the principles to required capabilities, and extends two principles:
\emph{reconcilable authority} among stakeholders and \emph{accountable derivation} of assets and results.
The requirements below develop these capabilities across agent governance, cross-domain policy enforcement, and hybrid execution assurance.

\subsection{Agent Governance}

\thrust[0em]{Runtime mediation.}
\emph{Complete mediation} requires authorization of every access.
Pre-execution review alone provides limited assurance that an agentic workload will remain within its authorized scope.
QCSC must mediate agent actions throughout execution, including tool calls, resource access, job dispatch, and execution of generated code and circuits, whether performed directly or through intermediary tools or services. Each action must be bound to an authenticated principal and authorized under its granted authority, declared workload purpose, and delegation constraints.
Delegation must not expand the grant from which it derives, and revocation must propagate to affected agents and workloads.

\thrust{Agent isolation.}
\emph{Least common mechanism} motivates minimizing shared state and dependencies among workloads. Agents, generated code, and subprocesses must operate within enforced boundaries on access to files, processes, memory, and networks. They must not be able to modify or bypass the mechanisms enforcing these boundaries.
Persistent agent memory and shared stores must enforce workload separation, with cross-workload access subject to explicit authorization and disclosure policies.

\thrust{Continuous re-verification.}
Applying \emph{fail-safe defaults} and \emph{complete mediation in time} requires authorization to remain grounded in valid evidence throughout execution. QCSC must detect when supporting evidence expires, is revoked, or no longer reflects relevant system state. Invalidation must propagate to dependent authorization decisions. Actions lacking required valid evidence must be denied or suspended pending revalidation.

\thrust{Multi-agent containment.}
\emph{Complete mediation enforces} aggregate limits on tool use, job dispatch, resource consumption, and disclosure across agents sharing a workload or delegated authority. It must correlate activity across workloads to detect policy evasion through shared resources or combined permitted actions. Policy-defined violations must trigger containment, including suspension or revocation of affected agents and workloads, while preserving evidence. These controls must operate independently of the agents they constrain.

\thrust{Provenance tracking and controlled disclosure.}
To track applicable restrictions and support authorization and disclosure decisions, applying \emph{accountable derivation}
requires maintaining tamper-evident provenance that links
input assets, authenticated agents, delegation chains, and generated plans, code, circuits, and results. Records must capture security-relevant actions and decisions, include reasoning traces where available, and remain subject to access and disclosure policies. Applying \emph{fail-safe defaults} requires controlled disclosure channels to enforce required approvals, declassification, sanitization, or anonymization before releasing protected information.

\thrust{Platform controls.}
\emph{Least privilege} requires narrowly scoped administrative authority, while \emph{separation of privilege} motivates independent approval for consequential actions. Platform agents must exercise administrative privileges only through APIs that enforce task-specific permissions. Their actions must be logged and, where reversible, accompanied by rollback information.
Destructive or disruptive actions, such as facility-wide shutdown, must require human approval. Debug agents must receive only information authorized for their task, with sensitive fields filtered according to policy.

\thrust{Input integrity and continuous evaluation.}
System agents performing decoding, mitigation, or calibration must consume authenticated telemetry and validated metadata.
\emph{Complete mediation} requires all agents to treat user-controlled metadata, retrieved content, and tool outputs as untrusted data. Such content must not confer authority to alter governing instructions or security policy.
QCSC must continuously evaluate agent decision quality, response latency, and compliance with role-specific operational limits.
Violations of defined thresholds or policies must trigger appropriate containment or escalation, including human oversight.

\subsection{Policy enforcement across trust domains} 

\thrust[0em]{Policy reconciliation and accountability.}
\emph{Reconcilable authority} requires agreement among stakeholders whose assets are used beyond their direct administrative control.\footnote{Participants at the 2026 Genesis Mission University/Science Philanthropy Summit identified negotiating \gls{ip} and contracts as a significant obstacle to large-scale partnerships~\cite{DOEPress2026}.} QCSC must allow stakeholders to specify conditions on asset use, reconcile those conditions before authorizing use, and verify that the enforced policy reflects their agreement. Stakeholders must be able to audit which assets and resources were used, how, and by whom.
Unresolved policy conflicts must block the affected use or disclosure.

\thrust{Security abstraction.}
Policies must express security requirements independently of a particular hardware vendor or software stack, aligning with \emph{open standards and specifications}. QCSC must map these requirements to enforceable controls and verifiable evidence in each execution environment. The requirements must retain their meaning as software, firmware, hardware, AI models, or deployment locations change. Such changes must trigger re-evaluation of affected policy conditions before dependent operations proceed.

\thrust{Attestation-gated asset release.}
Sensitive code and data must be cryptographically protected, with decryption keys released only when verified evidence shows that the receiving environment satisfies policy. Release decisions must \emph{verify recipient identity} and the evidence's freshness and binding to the receiving environment. Policies may constrain the trusted computing base, certification level, operational state, physical protections, or location.
Attestation must be supplemented by trusted evidence for required properties outside its coverage. \emph{Continued authorization} to retain or use released assets must remain subject to re-verification and revocation. 

\thrust{Cross-organizational obligation propagation.}
QCSC must enforce applicable legal restrictions and stakeholder-defined conditions on asset use, including permitted purposes and disclosure. These obligations must \emph{follow protected assets across organizational boundaries} and extend to \emph{derived information} where applicable. When assets are combined or transformed, QCSC must track their provenance and determine the obligations governing the resulting artifacts.
Any relaxation of those obligations must require authorization from the relevant authority. A change in representation or ownership must not itself permit disclosure across an otherwise unauthorized boundary.

\subsection{Hybrid Quantum--Classical Execution Assurance}

\thrust[0em]{Misuse protections.}
\emph{Fail-safe defaults} require workloads to remain within authorized safety and resource bounds. QCSC must reject or contain operations that violate these bounds, including circuits or control sequences that damage hardware, destabilize calibration, interfere with co-located workloads, or exceed allocated resources. These protections must operate independently of the workload and its agents.

\thrust{Integrity of quantum operating conditions.}
Noise, timing sensitivity, and probabilistic measurements complicate the detection of integrity violations. 
\emph{Complete mediation requires} monitoring 
policy-relevant operating conditions and detecting deviations that threaten execution accuracy or device safety.
\emph{Accountable derivation} requires recording these deviations, associating them with affected computations, and flagging potentially compromised results to prevent their unqualified use. \emph{Reconcilable authority} requires the platform to support policy-defined responses, including suspension, recalibration, or repetition of affected computations.

\thrust{Quantum--classical co-execution guarantees.}
QCSC must meet workload-specific latency and throughput requirements for error correction and closed quantum--classical loops despite concurrent use of shared infrastructure.
\emph{Least common mechanism} requires resource allocation and isolation to limit interference that could violate these requirements. For syndrome processing or decoding on external classical resources, QCSC must protect the confidentiality, integrity, freshness, and ordering of exchanged data and correction decisions. Where inline policy evaluation would exceed the control loop's timing budget, 
\emph{fail-safe defaults} require that authorization must precede the time-critical operation, and execution must stay within authorized operations and operating bounds.
\emph{Accountable derivation} requires that timing violations must be recorded and reflected in the status of affected results.

\section{QCSC Security Reference Architecture}
\label{sec:arch-overview}

\begin{table*}[t]
\centering
\scriptsize
\setlength{\tabcolsep}{4pt}
\renewcommand{\arraystretch}{1.05}
\caption{QCSC Security Mechanisms}
\label{tab:secmechanisms-domains}

\begin{tabularx}{\textwidth}{@{}
    >{\raggedright\arraybackslash}p{0.23\textwidth}
    *{3}{>{\raggedright\arraybackslash}X}
@{}}
\toprule
\textbf{Mechanism} &
\textbf{Agentic Automation} &
\textbf{Data Sharing and Research at Scale} &
\textbf{Hybrid Quantum--Classical Computing} \\
\midrule

\textbf{Identity}\par
Establish and verify the identity of principals, assets, and platforms.
&
Agent and model-version identity, verified identities, explicit delegation
&
Signing authority bounded by principal's policy, contract-based identity
&
Composite infrastructure identity, QPU identity, 
\acrshort{puf} / cryo fingerprint \\
\midrule

\textbf{Reference Monitor}\par
Mediate every access request and enforce security policy.
&
Stateful mediation, information flow control
&
Compliance and policy monitored and verified at every trust domain crossing,
disclosure gateways, contract-based authorization and verification
&
Multi-tenancy or trusted execution environment monitored \\
\midrule

\textbf{Containment \& Isolation}\par
Limit the scope of compromise by separating workloads, data, and
infrastructure into protected domains.
&
Fully mediated sandboxes, microVM isolation
&
Confidential code and data encapsulation
&
Qubit isolation \& fault containment, confidential error correction,
authenticated compiler / scheduler / control path, physical shielding \\
\midrule

\textbf{Provenance \& Disclosure}\par
Track data origin, lineage, ownership, and activity for monitoring and analysis.
&
Signed action provenance, reasoning traces, delegation chains, artifact binding
&
Information flow control, verifiable logs
&
Proof of execution \\
\midrule

\textbf{Detect, Respond, Revoke}\par
Identify violations, trigger remediation, and remove credentials or resources.
&
Transactional revocation, kill switch, circuit breakers,
freeze-not-terminate, human approval
&
Halt, rollback, or re-negotiate on compliance drift and deviation
&
Misuse detection, deviation monitoring and response, tamper detection,
coupler disable, reset, halt, access revocation,
classification of quantum workload intent \\
\midrule

\textbf{Contract}\par
Define and enforce policies and conditions governing sharing among principals.
&
Policy-based authorization, policies bound to intent
&
Multi-party negotiation, signed non-repudiable contracts,
re-negotiation on scope or goal change
&
Hybrid compute contract, confidential hybrid co-execution,
timing and latency policy, error correction, qubit fidelity,
operational conditions \\
\midrule

\textbf{Attestation}\par
Provide verifiable evidence of identity, integrity, configuration,
and security state.
&
Attested workloads; attested model artifacts, risk-scored contextual scope,
code-signing gates
&
Contract-based secret release iff operational state is within policy,
jurisdiction + residency binding, proof of execution
&
Proof of quantumness, proof of execution bound to result,
attestable calibration epoch, composite attestation (hw/sw/state) \\

\bottomrule
\end{tabularx}
\end{table*}

\begin{figure*}[t]
  \centering
  \includegraphics[width=\textwidth]{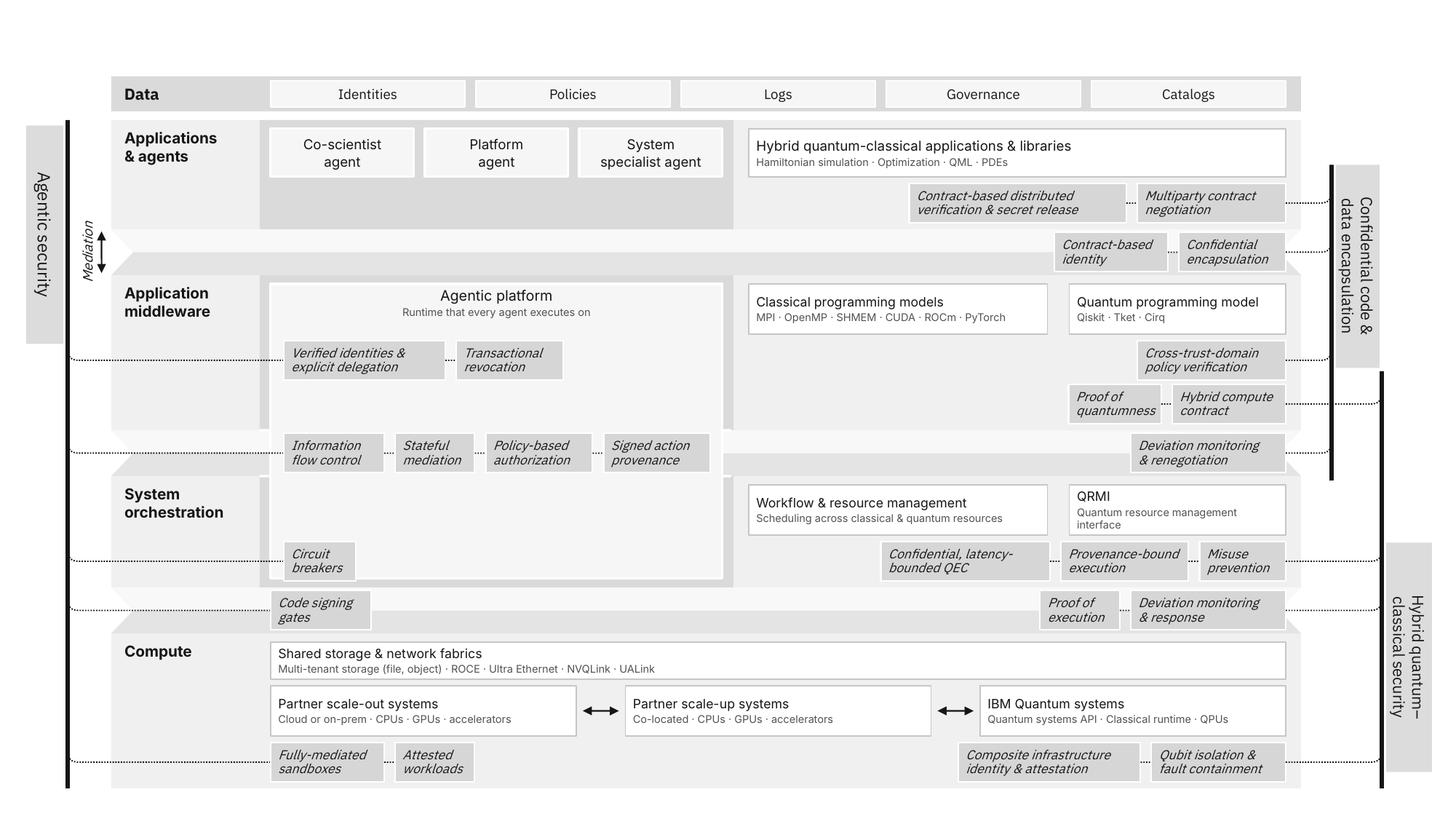}
  \caption{QCSC security reference architecture.
  }
  \label{fig:qcsc-arch-2}
\end{figure*} 

This section develops a security reference architecture that composes mechanisms to satisfy the requirements above.
Table~\ref{tab:secmechanisms-domains} identifies the core mechanisms, their purposes, and their roles across agentic automation, data sharing, and hybrid execution.
\autoref{fig:qcsc-arch-2} shows how these mechanisms compose across the QCSC stack, encompassing agents, platform services, cross-domain interactions, and classical and quantum infrastructure.

We begin with controls governing autonomous agents.
We then introduce mechanisms for multi-stakeholder computation across trust domains, followed by protections for hybrid quantum--classical execution. An expanded Molten Salts workflow illustrates how these components operate together.
Finally, Appendix~\S\ref{sec:agents-and-cdes} examines the interaction between agent governance and the sharing framework.

\subsection{Agentic Security}
The agentic layer adds controls for AI infrastructure and agents operating over quantum--classical resources.
Because this infrastructure shares an HPC foundation with the underlying platform, the architecture draws on the security analysis in draft NIST SP 800-239~\cite{NIST800239}.
We focus here on the additional protections required for shared resources, agent authority, and model-driven behavior.

Three concerns guide the design. First, agentic workloads can contend with scientific computation and quantum error correction for compute, network bandwidth, power, and cooling. Second, agents exercise distinct forms of authority: co-scientist agents access scientific assets and construct workloads; platform agents manage resources and availability; and system agents influence calibration, device control, and result accuracy. Third, model-driven decisions depend on context and tool responses and may vary across runs. Prompt injection, poisoned dependencies, manipulated metadata, and general non-determinacy in model inference can redirect these decisions toward unauthorized actions.

\thrust{Agentic platform.}
The agentic platform provides a common execution and governance substrate for co-scientist, platform, and system agents.
It mediates access to assets, resources, and services, enforces policies at trust-domain boundaries, and records security-relevant actions. The substrate must accommodate role-specific isolation and timing requirements, particularly for system agents in control loops.

The platform uses HPC resources connected by high-speed interconnects. Resource partitioning and network segmentation separate agent execution from quantum control and other HPC workloads, with administrative access restricted through the HPC management zone. Platform attestation reports this configuration.
Deployments may use fixed partitions or dynamically reassign resources among domains. Cross-domain reassignment requires resource-specific sanitization and zeroization of residual state before admission to the receiving domain.

\thrust{Fully mediated sandboxes.}
The platform executes each agent in a hardware-isolated sandbox with a reference monitor protected from modification by the agent.
The monitor authorizes externally effective operations according to the agent's identity, role, granted authority, and applicable workload policies. Agents have no direct external network access.
They interact with resources and services through a coarse-grained platform API whose operations are explicitly authorized.

Co-scientist agents discover and request data and tools through the platform catalog. Generated code and circuits remain sandboxed until approved release. Platform agents access resource-management operations subject to quotas and scoped administrative permissions. Fine-grained placement controls are restricted to   
limit targeted co-location with other tenants. System agents receive only the interfaces and inputs required for their decoding, mitigation, calibration, or fault-response tasks.
For time-critical operations, authorization and operating bounds are established in advance and enforced through mechanisms compatible with the control-loop timing budget.

\thrust{Information flow control and signed provenance.}
The reference monitor tracks asset provenance and applicable handling obligations, using them to enforce policies on asset access, combination, and disclosure. It records security-relevant inputs, actions, decisions, and generated artifacts, together with reasoning traces where available. Authenticated, tamper-evident records persist beyond the lifetime of an individual agent or workflow and remain subject to access and disclosure controls.

Behavioral monitoring assesses observable actions and outputs for deviations from authorized objectives and operational bounds.
Policy enforcement remains independent of these assessments.
Suspected violations trigger policy-defined restrictions, containment, or human review, accounting for uncertainty and false positives.

Platform-agent debugging access is scoped to the assigned incident and affected workloads. Debugging output is filtered to remove unauthorized tenant information, and tenant-controlled text is treated as untrusted input. Each session produces a signed record of access and actions. Authorized auditors, including regulators where applicable, receive scoped evidence supporting assessment of policy and regulatory compliance.

\thrust{Code signing gates.}
Code-generation capabilities are exposed only to co-scientist and platform agents. Platform agents execute generated management scripts within their own sandboxes, accessing other resources through the platform API. Co-scientist agents may generate code and circuits for execution on QPUs, GPUs, or connected cyber-physical systems.

A code signing gate checks each artifact against applicable policies, caller authority, declared purpose, provenance, and target-environment constraints. Approval binds the artifact's identity to the authorization and conditions under which it may execute. The gate signs approved artifacts, and designated execution environments verify the signature and associated authorization before accepting them. Artifact approval remains subject to runtime mediation, isolation, and safety controls.

\thrust{Continuous agent validation and response.}
An independent validation service evaluates platform and system agents against role-specific service-level objectives.
Using authenticated telemetry and execution outcomes, it measures decision quality, response latency, resource use, and compliance with operational limits. Relevant indicators include excessive resource allocation, missed control-loop deadlines, overdue calibration, and degraded qubit fidelity.

Threshold violations trigger policy-defined responses, including restricting authority, suspending affected operations, restarting an agent from an approved state, or escalating to a human operator. Because degraded outcomes may reflect device faults, environmental changes, or adversarial activity, responses preserve evidence and account for diagnostic uncertainty.

\subsection{Security of Shared Assets and Resources}

Shared QCSC workloads combine assets and resources governed by different stakeholders. The architecture must preserve their conditions on use and disclosure as assets cross trust boundaries and agents adapt execution plans. \gls{cde} provides a framework for negotiating these conditions, binding them to protected execution, and controlling asset and result release.
It also governs changes to the authorized scope or execution environment during runtime.

\begin{figure}[t]
  \centering
  \includegraphics[width=\columnwidth]{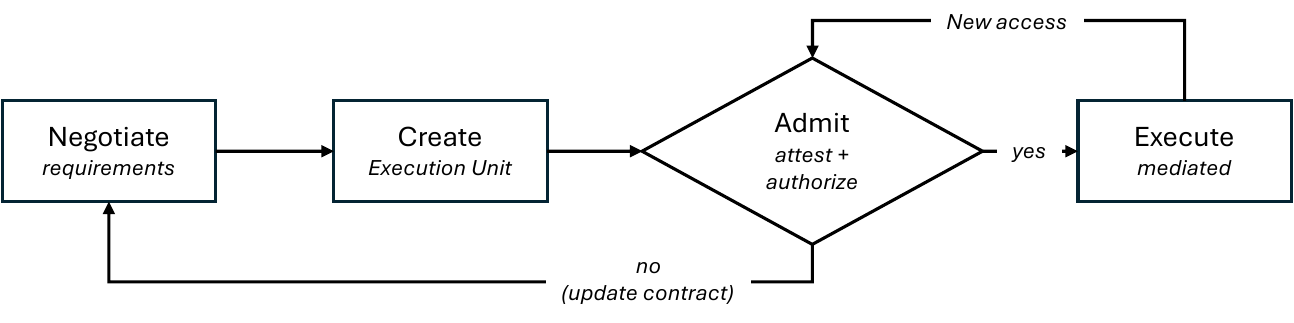}
  \caption{\acrshort{cde} lifecycle. Stakeholders negotiate the conditions for resource access and build the encapsulated execution unit. Before releasing protected assets, they verify that the execution environment satisfies the contract. Access to resources beyond the contract's scope repeats the cycle.
  }
  \label{fig:cde-lifecycle}
\end{figure}

\autoref{fig:cde-lifecycle} illustrates the workload lifecycle.
Stakeholders first reconcile their requirements and establish a contract. The platform then instantiates an execution environment whose properties are verified against the contract before protected assets are released. Execution proceeds under runtime mediation. New asset needs or changes that invalidate contractual conditions trigger renewed authorization and, where necessary, renegotiation.

\thrust{Multiparty contract negotiation.}
Asset owners specify conditions on access, use, execution, and disclosure. These may express abstract properties, such as isolation or assurance levels, or require specific hardware, software, or security mechanisms. Contract negotiation reconciles these requirements with the capabilities of available execution environments and the assets of other stakeholders. The resulting signed agreement identifies the permitted assets and operations, required protections, and evidence needed to verify them.

Requirements may conflict with one another or with available resources. For example, a dataset's location constraint may exclude facilities offering the required GPUs.
Negotiation can identify alternatives acceptable to the affected stakeholders. An asset owner might accept enclave-protected execution at another facility as an alternative to a preferred location, provided mandatory residency and other legal constraints remain satisfied. If no acceptable agreement is reached, the affected use cannot proceed.

\begin{figure}[t]
  \centering
  \includegraphics[width=\columnwidth]{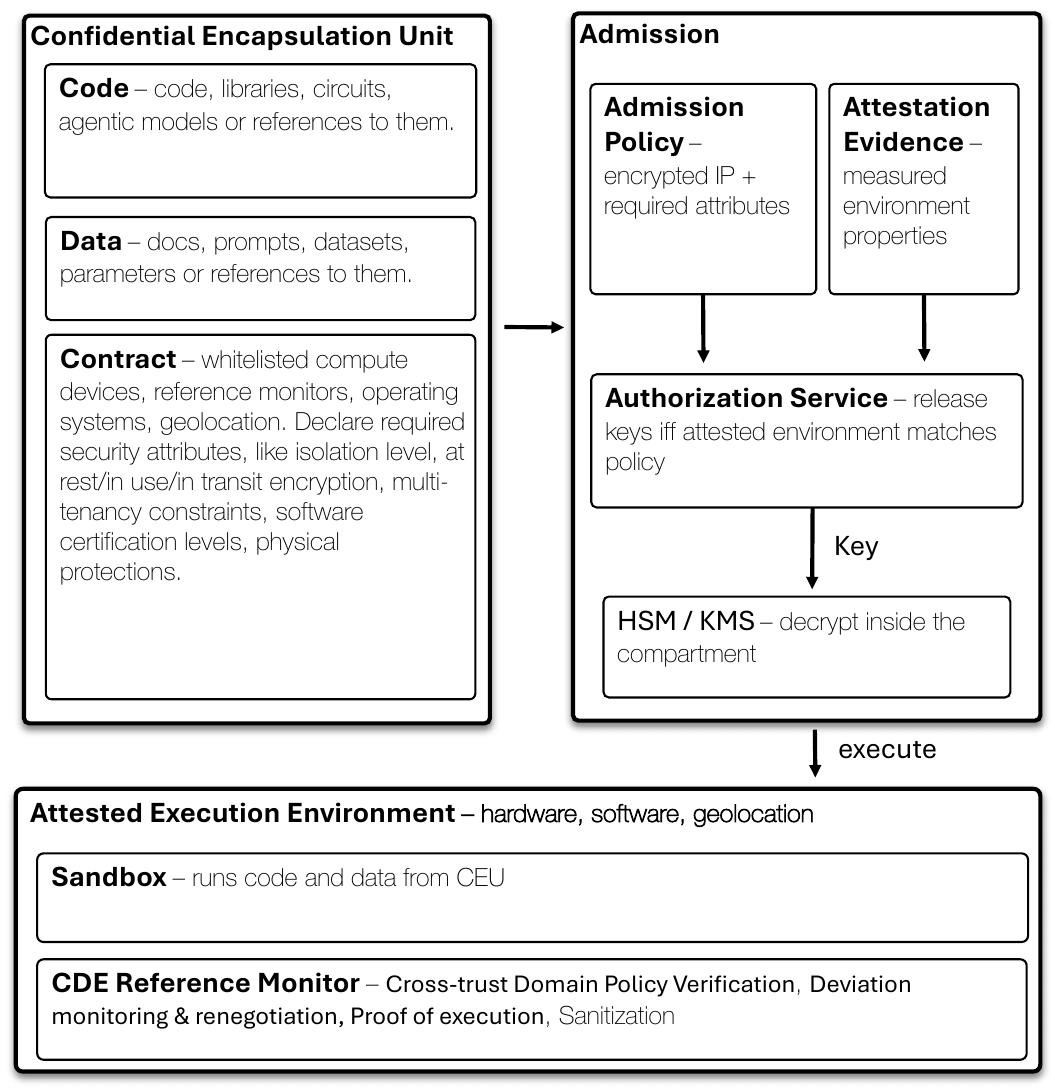}
  \caption{\acrshort{cde} components. The execution unit binds code, data, resources, and
  policy. Admission releases secrets only when attested environment properties
  satisfy the admission policy. The runtime mediates execution and records provenance.}
  \label{fig:cde-stack-admission2}
\end{figure}

\thrust{Confidential encapsulation.}
A workload executes within one or more Confidential Encapsulation Units (\acrshort{ceu}s). Each CEU binds a task's code, data, resource requirements, and contract into a portable execution unit. Code and data may be embedded or referenced through authorized retrieval interfaces. Code may include executables, libraries, circuits, scripts, or agents. Instantiation establishes the protected environment in which the task executes.
The contract specifies the required protections; their realization depends on the target platform's hardware, software, and trusted enforcement components.

CEUs may themselves be shared as assets and composed into workflows. Access and composition remain subject to the applicable stakeholder requirements. Discovering another CEU does not itself authorize access to its contents or capabilities.

\ipit{Contract-based identity.}
A CEU's authenticated identity is bound to its governing contract and granted capabilities. This binding allows asset providers and execution services to verify the authority granted to the CEU.
Changes to the contract or granted authority require an updated, verifiable binding before the affected operations proceed.

\ipit{Distributed verification and asset release.}
An asset owner authorizes release only after verifying the evidence required by the contract. Specifically, the CEU first obtains signed attestation evidence for contract-relevant execution properties, bound to its \acrshort{tls} credentials issued by the QCSC \gls{ca}. It then establishes an \acrshort{mtls} session with the owner's attestation-gated release service and presents its certificate and evidence.
Finally, the service verifies recipient identity, certificate validity, evidence freshness and credential binding, and satisfaction of the applicable policy.

Assets may be transferred over the authenticated channel or provisioned as ciphertext, with decryption keys released to the authorized environment. \acrshort{hsm}-backed key management
can protect stored keys and release operations; protection after release depends on the receiving environment. Contracts may require validated cryptographic modules, such as modules validated under FIPS 140-3 \cite{fips140-3}, alongside separate evidence about execution-environment protections.

\thrust{CDE reference monitor.}
The reference monitor mediates CEU execution according to the governing contract. It controls ingress and egress, authorizes resource access, and enforces disclosure conditions. Its enforcement mechanisms must remain protected from modification or bypass by the workload. \autoref{fig:cde-stack-admission2} shows these runtime controls alongside admission and asset-release components.

\ipit{Cross-domain policy enforcement.}
Resource accesses and boundary transfers are checked against the contract and current authorization. Result disclosure additionally considers provenance and inherited handling obligations. Required sanitization, anonymization, or declassification occurs through authorized release procedures.
Where stakeholder approval is required, disclosure remains suspended until that approval is obtained.

\ipit{Deviation monitoring and renegotiation.}
Execution may require new assets or resources as plans evolve or failures occur. Changes in the environment may also invalidate previously verified conditions. The reference monitor detects policy-relevant changes and applies the contract's prescribed response, including restriction, remediation, notification, or renegotiation. Affected operations remain blocked until their conditions are satisfied.

Authorized changes may result in a new CEU or an update to an existing CEU. In either case, revised terms require the affected stakeholders' agreement and renewed verification before expanded authority or access is exercised. The execution record links the change to the applicable contract and authorization.

\ipit{Execution evidence.}
An authenticated, append-only, tamper-evident log records security-relevant actions, policy decisions, asset releases, and contractual changes. Records link the CEU and its contract to input assets, generated artifacts, execution conditions, and results. They support attribution, provenance reconstruction, and assessment of contractual compliance within the logging mechanism's coverage and trust assumptions. Log redaction may be required.

\ipit{Sanitization.}
On completion or termination, the platform sanitizes residual state before releasing resources for reuse. Cleanup follows the contract and resource-specific requirements, including clearing classical memory and storage, resetting allocated qubit registers, and removing workload-specific control buffers and cached state.

\subsection{Security of the Hybrid Quantum--Classical Execution}
QCSC extends classical \gls{hpc} infrastructure with quantum devices and middleware for coordinating hybrid workloads.
Our architecture builds on the NIST HPC security overlay~\cite{NIST800234} and adds controls for quantum execution, device operation, and their interactions with classical resources.

Three concerns motivate these additions.
First, quantum device performance depends on physical-control systems, environmental conditions, calibration, and maintenance.
Second, noise and probabilistic measurements complicate the detection and attribution of integrity violations.
Third, sufficiently capable quantum systems may support prohibited uses, including unauthorized cryptanalysis.
The architecture therefore combines device-specific assurance, protected co-execution, isolation, provenance, and controls for preventing misuse.

\thrust{\Glspl{PoQ} and composite attestation.}
The architecture distinguishes evidence of quantum capability from evidence about a particular device and its operating state.
Where applicable, a \gls{PoQ} protocol allows a classical verifier to assess evidence of quantum capability under the protocol's computational assumptions~\cite{FOCS:BCMVV18,N:KahanamokuMeyerChoVazYao21}. Appendix~\S\ref{sec:advantage} compares this kind of evidence with other ways of supporting a claim of quantum advantage.
Such a proof does not by itself identify the device, establish input/output confidentiality, or verify the correctness of an arbitrary scientific computation (although the techniques behind \glspl{PoQ} also underlie classical verification of quantum computations~\cite{FOCS:Mahadev18a}). Its integration with workload execution must preserve the protocol's verification conditions and account for its overhead.

For device-specific assurance, the proposed architecture binds authenticated device identity to evidence about hardware, firmware, software, and operational state. Manufacturer- or provisioning-rooted credentials identify the device and its trusted measurement components. Secure and measured boot provide evidence about the participating classical and control stacks.
Attestation claims identify the measured components, reference versions, measurement times, and applicable verification policy.

Operational evidence includes timestamped calibration records, benchmark-derived quality metrics, maintenance status.
Calibration claims report the procedure performed and whether its acceptance criteria were met, without requiring disclosure of proprietary tuning parameters. The coverage and trust assumptions of each measurement path must be explicit, particularly for analog and physical components.
Maintenance mode blocks scientific execution, and return to service requires renewed verification of the affected conditions.

\thrust{Confidential, latency-bounded error correction.}
When syndrome processing or outer-code decoding executes on HPC resources, the workload's trusted execution boundary extends to those functions and their communication paths.
The proposed design uses hardware-isolated execution to protect syndrome data, decoder state, and correction decisions from unauthorized use. Trusted I/O, reserved communication, and compute capacity support the required latency and throughput.

End-to-end timing includes measurement delivery, communication, decoding, and return of correction decisions.
Its bounds depend on the error-correction scheme, control schedule, and device characteristics.
Confidential execution and I/O protections must be evaluated against these bounds; hardware isolation alone does not establish timing guarantees.

\thrust{Qubit isolation and fault containment.}
Time-shared execution uses reset procedures before qubits are reused across protection domains, with residual-state risks characterized for the device.
Where spatial sharing is supported, circuit mapping confines workloads to assigned partitions.
Their effectiveness requires device-specific validation; workloads whose isolation requirements cannot be met require temporal separation or dedicated resources.

Physical protections include controlled access, shielding, and monitoring of relevant environmental conditions, such as temperature, vibration, and electromagnetic interference.
Detected deviations trigger policy-defined responses and are reported alongside the results of potentially affected computations.

\thrust{Provenance-bound execution.}
Device state may change between admission, scheduling, and result generation.
Execution records therefore bind each result to the device identity, circuit and software versions, relevant calibration evidence, execution interval, and observed operating conditions.
They record timing violations, maintenance events, and deviations from contractual requirements.

This evidence allows requesters to assess whether execution remained within accepted conditions and whether results require further validation or recomputation. It supports execution assurance without substituting for application-specific checks of scientific accuracy.

\thrust{Misuse prevention.}
Scientific, calibration, maintenance, and administrative execution paths pass through authorized interfaces with role-specific permissions. General workload interfaces withhold unrestricted pulse-level control, while privileged control functions operate within explicit authorization and safety bounds.
Calibration jobs are admitted for execution only when authenticated provenance, policy approval, and sanity-check validation requirements are met.

Specifically, admission checks assess circuit structure, resource demands, target compatibility, declared purpose, and available provenance. Circuit size and predefined patterns may trigger additional review but do not themselves establish prohibited intent or safety. Runtime monitoring correlates actions and artifacts across workloads to identify suspected misuse.
Policy-defined responses include restriction, suspension, credential revocation, and escalation to an authorized reviewer.

\subsection{Molten Salts++ on a shared QCSC platform}
\label{sec:molten-salts-plus-plus}

\begin{figure*}[t]
  \centering
  \includegraphics[width=\textwidth]{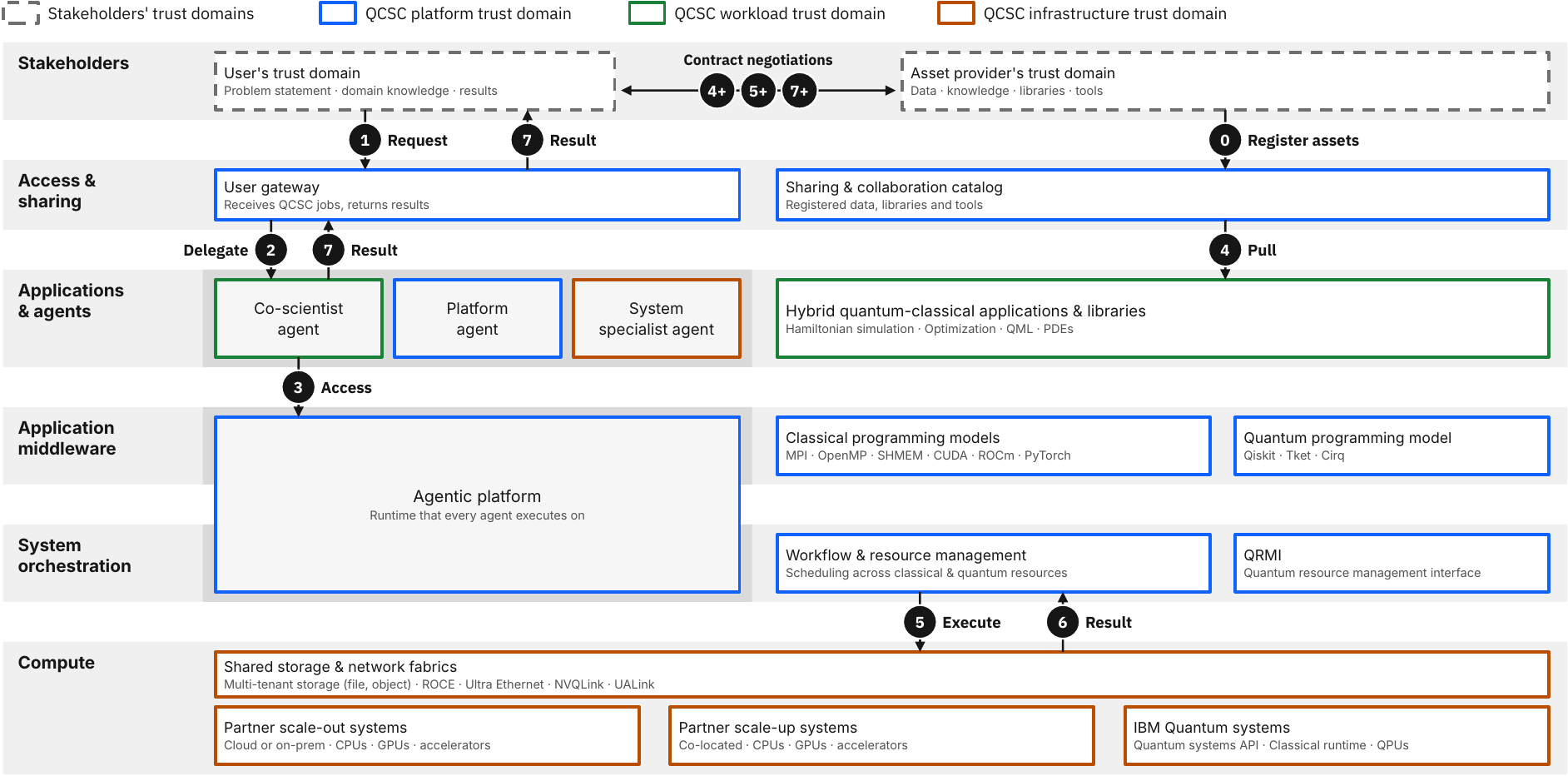}
  \caption{High-level overview of Molten Salts++ execution on a shared QCSC platform.}
  \label{fig:qcsc-arch-flow}
\end{figure*}

Molten Salts++ is a proposed agentic extension of the workload described in Section~\ref{sec:molten-salts}.
It illustrates how the architecture supports adaptive scientific exploration using assets and resources governed by several stakeholders, exemplifying a quantum--classical distributed workflow~(\S\ref{sec:patterns}) and the associated security challenges. In this hypothetical scenario, ORNL, Cleveland Clinic, and IBM contribute research data, methods, software, and computing resources under distinct policies. The platform also hosts other campaigns. CDE governs the agreements, execution environments, and disclosure conditions through which these contributions are combined. We follow the asset and control flow in \autoref{fig:qcsc-arch-flow}.

\thrust{Intent capture.}
A scientist submits a QCSC job (\bbcircle{1}), and the platform instantiates a co-scientist agent (\bbcircle{2}) under the requester's granted authority. The agent interprets the objective, develops experiments, prepares tasks, and evaluates results. Here, the objective is to \emph{estimate tritium-binding free energies across candidate FLiBe compositions to support fusion-blanket design}. Its actions remain subject to workload policies, resource limits, and delegation constraints. 

\thrust{Accessing shared assets.}
The agent discovers tools and datasets through the Sharing \& Collaboration catalog. Platform permissions determine which metadata it may inspect, including descriptions of ORNL research assets (\bbcircle{3}). Access to protected content requires a negotiated contract and a CEU containing the co-scientist agent. ORNL verifies the required evidence before releasing the requested assets (\bbcircle{4}, \bbcircle{4+}).

Stakeholders agree on permitted assets, combinations, resources, derived uses, disclosure, and applicable residency and export-control constraints. For illustration, ORNL may require execution on \gls{tee}-backed nodes within a specified national laboratory.
The contract records the permitted locations, required TEE properties, approved software, and associated \gls{sbom}.
Verification establishes whether the deployed environment satisfies these conditions. Stakeholders or their representatives approve terms only within their authority. The signed contract is bound to the CEU's enforced policy.

\thrust{Computation tasks.}
The co-scientist agent develops a campaign specifying candidate compositions, fragment decomposition and solver routing, accuracy targets, resource limits, refinement steps, and energy reconstruction. The code signing gate checks generated artifacts against applicable policies, caller authority, declared purpose, provenance, and target constraints. Approved signatures bind artifact identity to the authorization and evidence supporting release.

The agent requests job scheduling through the platform API (\bbcircle{5}). A platform agent coordinates resource allocation within permissions enforced by the platform. Required agreements involve the requester, asset owners, and resource providers.

The campaign is organized into three task CEUs: a refinement loop with scoped access to ORNL assets; an electronic-structure decomposition and routing task; and a hybrid SQD task combining quantum sampling with classical recovery and diagonalization.
Each CEU includes the runtime and verification metadata needed for admission. Attestation evidence originates from trusted platform components and services. Access to agentic services, tools, and other CEUs remains subject to the governing contracts and reference monitors.

\thrust{Scheduling and pre-execution verification.} 
The platform schedules task CEUs across eligible classical and quantum resources. Admission checks both directions of trust: the environment must satisfy asset-protection requirements, and the artifacts must satisfy infrastructure policies. Checks include artifact signatures, authorization, target compatibility, and applicable misuse controls.

If either set of conditions fails, the platform seeks another eligible environment or coordinates authorized renegotiation (\bbcircle{5+}). Affected asset release and execution remain blocked until the conditions are satisfied.

For classical stages, ORNL can verify the required TEE identity, software measurements, and placement evidence before releasing data. Before a circuit is dispatched through QRMI, authenticated calibration and error-rate evidence is checked against the operating conditions assumed during compilation and task admission. These checks support execution assurance, but experimental acceptance still depends on validation.

\thrust{Execution.}
The data plane transfers inputs, intermediates, and operational metadata under contractual confidentiality and disclosure rules.
Execution environments enforce workload isolation, scoped access, and resource limits. Timing-critical stages receive the compute and communication resources required by their hybrid compute contracts. Fault-tolerant deployments additionally protect any externally executed error-correction functions.

System agents monitor device conditions and provide authenticated operational evidence. The scientific task evaluates SQD convergence and energy estimates against its acceptance criteria.
Changes to circuit placement or sampling allocations follow authorized scheduling and workload policies. Insufficient convergence, unexpected estimates, or operating-condition violations may trigger additional sampling, review, or recomputation within the approved resource envelope.

If an evolving plan requires an asset or resource outside the current contract, the reference monitor blocks the affected operation. Stakeholders may authorize revised terms, followed by renewed verification and either an updated CEU or a new one.
Execution records link results to the relevant artifacts, contracts, calibration evidence, observations, and policy decisions.

\thrust{Post-execution verification and results.}
Task results return to the workload with execution evidence and applicable handling obligations derived from their inputs (\bbcircle{6}). The co-scientist agent assesses this evidence alongside scientific validation results and may request further computation within its authority. Results reach the user through a controlled disclosure gateway (\bbcircle{7}). The gateway evaluates release against applicable policies and provenance, applying required redaction, sanitization, or approval procedures.
Requests for additional disclosure require authorization from the relevant stakeholders under the governing policies (\bbcircle{7+}).

Conversational workflows may pause for user feedback.
The platform stores authenticated, encrypted checkpoints and resumes them only after re-verifying the receiving environment and current authorizations. Intermediate results remain subject to the same disclosure controls.

Tamper-evident records support accounting for whose assets were used, by whom, where, when, and for how long.
Authorized users and auditors can inspect the evidence to assess contractual compliance within its recorded coverage and trust assumptions.

\section{Research Agenda}
\label{sec:research-agenda}

The agenda is organized under three initiatives. All three are grounded in the same QCSC workflow in which an agent partitions a problem, generates circuits at runtime, dispatches them to a QPU that returns a sampled distribution, and reassembles a classical result. Each initiative identifies research problems that would not exist, or would take a materially different form, on a classical-only platform.
 
\subsection{Agent Security}
\label{subsec:ra-agents}

Agentic automation can accelerate discovery and broaden access to quantum computing, but its benefits depend on governing adaptive behavior under bounded authority.
The research challenge is to determine which guarantees can be enforced, which require empirical validation, and what evidence supports continued operation as workloads and infrastructure change.

\researchobjective{
    
\nipit{Enable governable scientific autonomy.}
Enable agents to formulate hypotheses, adapt plans, discover resources, and conduct long-running research campaigns with useful autonomy, within stakeholder-approved limits on authority, resource consumption, and effects without requiring continuous human intervention.
    
\nipit{Protect shared infrastructure and scientific outcomes.}
Isolate agents and workloads, constrain privileged quantum-system control, and detect, contain, and recover from compromise or degraded behavior.

\nipit{Establish verifiable assurance for agent-driven research.}
Enable continuous auditing and certification of agentic systems by linking agent actions to independently verifiable evidence of authority, provenance, and policy compliance, complemented by behavioral monitoring and risk-bounded recovery.
}

\subsection{Data Sharing and Research at Scale}
\label{subsec:ra-sharing}

An ecosystem of shared data, tools, models, and expertise can expand QCSC capabilities beyond those of its computing resources alone.
Realizing this potential requires mechanisms through which stakeholders can authorize collaboration, protect valuable assets, and verify compliance across trust domains.

\researchobjective{

\nipit{Mutually Distrusting Autonomous Contracts.}
Design contract abstractions and protocols that reconcile security requirements across stakeholder policies onto concrete system mechanisms, remain enforceable as hardware, software, and operating conditions evolve, and enable renegotiation when runtime and contractual conditions diverge.

\nipit{Continuous Verification Across Heterogeneous Infrastructure.}
Establish protocols and mechanisms that verify and continuously monitor contract conditions across hybrid quantum--classical domains with provable coverage, allowing stakeholders to trust that contractual guarantees are being maintained, even when they cannot directly observe or audit all system components.

\nipit{Security Reconciliation Strategies.}
Develop strategies that identify and resolve conflicts between stakeholder policies via alternative execution strategies or deployment scenarios (workload composition, computational methods, sharing boundaries or disclosure mechanisms) that satisfy each stakeholder's requirements.
}

\subsection{Hybrid Quantum--Classical Assurance}
\label{subsec:ra-hybrid}
\label{sec:research-agenda-quantum}

A \gls{ftqc} with HPC exemplifies a hybrid quantum--classical platform that must provide assurance comparable to that of classical resources, enabling stakeholders to express trust requirements and enforce security policies.
Without such assurance, stakeholders in government, finance, healthcare, and national laboratories may be reluctant to entrust sensitive workloads to quantum resources.

\researchobjective{

\nipit{Prevent Unauthorized or Harmful Quantum Computation.}
Create independently verifiable mechanisms combining workload classification, authorization, and runtime controls to prevent unauthorized and harmful quantum computation while preserving scientific openness and privacy.

\nipit{Verifiable Quantum Computing.}
Develop mechanisms such as proof of quantumness through which quantum systems produce cryptographic evidence about the execution and capabilities of quantum computations.

\nipit{Assured Quantum Infrastructure.}
Establish the security, assurance, and governance foundations required for quantum--classical architecture to meet the security levels required by government, financial, healthcare, and other regulated sectors.

\nipit{Secure Quantum Multi-Tenancy.}
Enable distrusting organizations to compute on shared quantum systems without exposing proprietary data, algorithms, or discoveries.
}

\section{Applicability to the Genesis Mission}
\label{sec:genesis}
 
Azhar's assessment of the data challenges facing the Genesis Mission observes that access-control and permissioning models must function across institutional boundaries without centralized ownership, and concludes that policy logic must be embedded directly within the underlying data platforms and AI pipelines \cite{azhar2026}. Our architecture addresses these challenges.

\nipit{The \acrlong{amsc} (\acrshort{amsc})}, a key component of the \gls{assp}, is intended to integrate and secure \gls{doe} computing resources, agents, models, data, experimental facilities, and network infrastructure. Its stated targets are unified APIs for data, model, and workflow access; a federated \gls{vo} identity model; interoperability between \gls{doe} facilities and commercial cloud service providers; and a reduction in time to insight from months to days through composable, AI-driven workflows. \gls{amsc} is therefore the substrate on which agentic automation, data sharing and research at scale, and hybrid quantum--classical execution are exercised. 

\nipit{The \gls{modcon}} develops reusable AI capabilities, tools, and services for the Genesis Mission. \gls{modcon} provides tools for creating standardized agent, model, and data cards, which are structured metadata documents describing these resources. This metadata includes information about each resource, such as its provenance, location, current authority, authentication requirements, intended use, obligations, and applicable licenses. Additionally, \gls{modcon} provides frameworks for collaboration across labs, industry, and academia.
\gls{modcon} therefore provides potential building blocks for agentic automation, data sharing and research at scale, and hybrid quantum--classical execution. 

\nipit{Quantum Genesis}
connects quantum computing with the Genesis Mission’s broader scientific infrastructure, creating an integrated ecosystem for HPC+AI+quantum. Its goals include improving quantum-system design, control, optimization, and error correction. By definition, it faces all the challenges of hybrid quantum--classical execution. 

\nipit{Quantum Genesis Priority Applications} include domains in which \gls{hpc} systems face fundamental scaling challenges and may be unable to verify quantum results efficiently. These applications therefore require execution provenance and other assurance evidence. 

\nipit{Federated identity and single sign-on}
support authentication and authorization to enable authorization of principals and cross-organizational delegation. This federated \gls{vo} identity model spans \gls{doe} facilities and commercial cloud service providers and maintains identities of principals in \gls{doe}, industry, and academia. It exemplifies the multi-hop, cross-domain delegation setting identified in our research agenda. Single sign-on could provide an enrollment surface for just-in-time credential issuance and bounded delegation.
 
\nipit{The \gls{amsc} API}
provides a unified interface to access data, models, agents, and workflows. It offers a development surface for quantum resources, verified tool-calling interfaces, and policy-aware scheduling. 
Workloads use this interface to generate, request, and verify cryptographic evidence.
 
\nipit{\gls{esnet}}
is the \gls{doe}'s high-performance network facility. It carries provenance chains bound to physical location and enables residency and cross-site attestation. High-speed connections that meet latency and bandwidth requirements allow assets to be used and controlled in situ rather than exposed through replication. 

\nipit{Inference-as-a-Service}
offers cloud-like access to a range of large language models (LLMs) and science foundation models running on Argonne National Lab’s high-performance computing (HPC) systems. 
It illustrates the containment problem in which a permitted inference endpoint becomes a covert exfiltration relay. Such an endpoint is a permitted channel that the reference monitor must mediate.

\nipit{The Genesis Mission Consortium}
provides opportunities for labs, industry, and academia to collaborate. It is a multi-stakeholder setting for contract negotiation and convergence. Each participating organization brings its own policies, environment, resources, and available mechanisms, which the CDE protocols must reconcile into a verifiable contract.
 
\section{Related Work}
\label{sec:related-work}

\subsection{Agentic Automation}
Agentic systems are beginning to automate a spectrum of scientific work, from literature synthesis and manuscript preparation to hypothesis generation, computational experimentation, and operation of laboratory instruments. Recent
surveys describe this progression from task-specific ``AI for science'' tools to agents that navigate an iterative discovery cycle of gathering evidence, formulating hypotheses, designing and executing experiments, and revising their
plans~\cite{wei2025agenticscience}. At the assisting end of this spectrum, FutureHouse's PaperQA2 retrieves and synthesizes scientific literature with 
claim-level citations~\cite{skarlinski2024paperqa2}, while OpenAI's Deep Research performs multi-step web research and Prism integrates literature search, scientific reasoning, and editing into a LaTeX-native workspace~\cite{openai2025deepresearch,openai2026prism}. Anthropic's Claude Science coordinates specialist agents, scientific databases, code, and HPC jobs while retaining the code and execution history needed to audit generated 
artifacts~\cite{anthropic2026claudescience}. These systems resemble parts of our co-scientist role, but primarily support a human-directed research process.

Other systems automate larger portions of the discovery loop. Google's Co-Scientist uses specialized agents to generate, criticize, rank, and evolve hypotheses and has reported experimental validation in biomedical
applications~\cite{gottweis2026coscientist}. Microsoft Discovery similarly orchestrates specialized agents over a graph-based knowledge engine, proprietary data, scientific models, and HPC simulations~\cite{microsoft2025discovery}. Domain-focused demonstrations include Coscientist, which planned and executed
chemical experiments through laboratory equipment~\cite{Boiko2023Emergent}, and
AlphaEvolve, which iteratively modifies code and uses automated evaluators to discover and optimize algorithms~\cite{novikov2025alphaevolve}. FutureHouse's
Robin connects literature-search and data-analysis agents to propose experiments and interpret their results~\cite{ghareeb2026robin}. Sakana AI's AI Scientist
automates idea generation, code development, experimental execution and analysis, and manuscript preparation and review~\cite{lu2026aiscientist}. Collectively, this work supports the feasibility of components of a QCSC co-scientist that translates a scientific objective into an adaptive campaign spanning literature, data, code, and heterogeneous compute.

These systems highlight a distinction central to our architecture:
scientific capability does not constitute a security enforcement mechanism. A co-scientist may retrieve untrusted literature, access proprietary data, generate executable code, allocate costly resources, or affect physical experiments. Reviews of AI
scientists consequently identify misuse, erroneous or irreproducible results, privacy and intellectual-property loss, and unsafe interaction with tools as deployment risks~\cite{tang2025risks}. Our contribution is complementary to the above systems: the QCSC platform treats the co-scientist as an untrusted principal, binds its delegated authority and artifacts to a CDE contract, and places data access, tool use, generated-code release, and execution behind independent reference monitors and provenance controls.

\subsection{AI Agents and Sandboxes}

Work on securing AI has addressed alignment, hallucinations, jailbreaks, and prompt injection, with many approaches relying on prompting techniques and guardrails~\cite{nemo-guardrails}. CaMeL separates privileged control flow from untrusted data using a dual-LLM design and applies capabilities to tool calls. As models evolved into tool-using agents, attention broadened to identity and delegated
authority~\cite{cosaiMCP2026,cosaiIAM2026,owaspAgentic2025}.
Workload identity frameworks such as SPIFFE/SPIRE~\cite{spiffe2026} provide
attested identities, while token-exchange mechanisms can connect agent identity and delegated authority to resource access~\cite{cosaiIAM2026}. Token exchange, rich authorization requests, and transaction tokens provide mechanisms for expressing scoped authorization context, while proposals such as
AAuth~\cite{aauth2026} make human authorization more explicit.

Security enforcement is also consolidating outside the agent as a platform capability. Agent-integrated systems such as IronClaw and Microsoft's Agent Governance Toolkit mediate tool calls and combine policy, identity, audit, and
runtime controls~\cite{ironclaw2026,microsoftAGT2026}. AI
gateways~\cite{agentgateway,contextforge,praxis} that inspect model inference requests and tool calls are an emerging design pattern~\cite{cosaiMCP2026}. Gateways and proxies may provide fine-grained authorization using policy engines such as OPA~\cite{opa2026} and Cedar~\cite{cedar2026}, or externalized decision points using the AuthZEN standard~\cite{authzen2026}.

Authorization controls alone do not isolate agents from the systems they operate on or can reach through the network; some platforms combine authorization with sandboxing. nono~\cite{nono} provides a lightweight sandbox using built-in isolation mechanisms in macOS (Seatbelt) and Linux (Landlock). Docker containers share the host kernel, motivating alternatives such as gVisor~\cite{gvisor}, which provides a userspace application kernel, and microVMs such as Firecracker~\cite{firecracker2026}. E2B~\cite{e2b2026} uses Firecracker-backed sandboxes to run AI-generated code. Firecracker can be configured without a guest
network interface, using vsock for host--guest communication, while Nanvix takes the approach of a purpose-built microkernel-based operating system. OpenShell~\cite{openshell2026} combines Linux kernel restrictions with a network egress gateway and OPA-based policies. This progression supports the broader conclusion that models should be treated as untrusted components and security invariants enforced by surrounding
systems~\cite{christodorescu2026agent}.
NVIDIA's Open Agent Safety Platform extends that boundary into hardware through Sentry, an out-of-band BlueField-4 DPU watchdog that can monitor and quarantine agents independently of their execution environment~\cite{nvidiaAgentSafety2026}.
Our architecture applies this systems-security approach to agents that construct and operate QCSC workloads.

\subsection{Data Sharing and Research at Scale}

\thrust{Autonomous contracts.}
Machine-speed contracting mechanisms have roots in Smith's Contract Net Protocol~\cite{Smith1980}, which introduced a model for autonomous agents to conduct procurement-style negotiations.
These interactions were later standardized in the FIPA (Foundation for Intelligent Physical Agents) Contract Net Interaction Protocol specification in 2002~\cite{FIPA2002}.
Researchers also developed iterated variants of the Contract Net Protocol, allowing agents to engage in multi-round counter-offers and progressive refinement of terms beyond single-shot bidding cycles.

Jennings et al.~\cite{Jennings1998} explored negotiation frameworks in which agents exchange proposals with rationale, supporting evidence, and justification. These approaches extend agent-to-agent negotiation with dialogue, enabling
participants to explain their positions and seek agreement.

The Open Grid Forum's Web Services Agreement (WS-Agreement) specification in 2007~\cite{WSAgreement2007} extended machine-readable agreements to services in distributed computing. WS-Agreement introduced agreement templates and lifecycle state management, addressing how contracts should be represented,
monitored, and managed in practice.

Policy languages address a related question: what exactly is being agreed to? Early efforts included the Platform for Privacy Preferences (P3P)~\cite{P3P1998}, which allowed websites to declare privacy practices in a standardized format that user agents could interpret and compare with user preferences. The Open Digital Rights Language (ODRL) provides a flexible
framework for expressing permissions, prohibitions, and duties over digital assets~\cite{ODRL2022}. The eXtensible Access Control Markup Language (XACML)~\cite{XACML3} supports attribute-based access control (ABAC), enabling fine-grained, context-aware authorization decisions based on subject attributes, resource properties, action types, and environmental conditions.

These efforts provide foundations for expressing constraints, negotiating agreements, and managing their lifecycle.
CDE connects these functions to verifiable execution conditions and runtime enforcement across trust domains. This requires addressing three challenges: (1) interpreting policy intent, including natural-language descriptions and novel
terms; (2) reconciling heterogeneous schemas without changing the meaning of stakeholder requirements; and (3) binding claims about execution to evidence that the relevant stakeholders can verify.

\thrust{Remote attestation and confidential computing.}
Decades of work have established foundations for remote
attestation~\cite{Arbaugh2004,Coker2011,TCG_TPM20_Library} and trusted execution environments (TEEs)~\cite{McKeen2013,amdsev2020snp,pinto2019demystifying,Hunt21,ozga2025ace}. TEEs have been extended to GPUs~\cite{h100}, and distributed TEE composition has also been explored~\cite{multitee}. The Integrity Measurement Architecture
(IMA)~\cite{IMA} provides software integrity measurement, with documented enterprise applications~\cite{sidhpurwala2020how}. More recently, work has explored confidential computing for quantum systems~\cite{CCQ}. Trochatos et al.~\cite{trochatos2023hardware} propose obfuscating analog control signals and removing decoy pulses within the cryogenic infrastructure before they reach the qubits.

The Remote Attestation Procedures (RATS) architecture, formalized in RFC 9334 in 2023~\cite{RATS}, provides a reference architecture for attestation across heterogeneous platforms, defining roles (attester, verifier, relying party), evidence concepts, and verification workflows. Complementing RATS, the Entity Attestation Token (EAT) specification~\cite{rfc9711} defines a standardized format for attestation claims.
Its common token structure supports interoperability, while evidence appraisal still requires platform-specific reference values and verification policies.

These works and standards provide foundations for trusted computing. Extending their guarantees across a heterogeneous, distributed combination of software, CPUs, GPUs, and QPUs introduces further challenges when agents compose
and adapt workflows at runtime. The abstraction and architecture proposed here connect these mechanisms to stakeholder contracts, asset use, and disclosure across the workflow.

\subsection{Hybrid Quantum--Classical Execution}

\thrust{Infrastructure.}
Beyond the United States, countries and international initiatives are developing hybrid quantum--classical systems that raise similar security challenges. These include collaboration across institutional boundaries, requirements to keep shared data
in situ, compliance mandates, policy differences, and federated identity, alongside continuing advances in quantum technology and autonomous agents. 

The \gls{eurohpcju} is developing a quantum computing infrastructure and ecosystem of ten systems across six different qubit technologies, integrated with European \gls{hpc} systems~\cite{BHUYAN2026165}. One of the projects supported by the
\gls{eurohpcju} is Q-Neko, a collaboration between the European Union and Japan that includes sixteen partner institutions from industry and research. Q-Neko is pursuing five main objectives:
``(1) develop a high-impact library of quantum-enabled solutions for complex scientific and industrial challenges, (2) create robust benchmarks and contribute to pre-standardisation efforts in HPC+QC, (3) contribute to the HPC+QC integration
software stack featuring, e.g. quantum error mitigation, (4) establish a technology roadmap enabling secure supply chains and future collaboration, and (5) enable extensive EU-Japan researcher exchanges and resource sharing.''~\cite{QNeko2026,Juelich2026}

The \gls{eosc} Federation provides shared data, compute, storage, and services through connected nodes, including nodes in Italy, Czechia, and the Netherlands, that support AI and
quantum technologies among their objectives.
G\'EANT contributes trusted connectivity, identity and access management, cybersecurity, and other services supporting an interoperable EOSC Federation  \cite{eosc2026}.
\section{Conclusion}
\label{sec:conclusion}

QCSC requires security controls that work together across agents, stakeholder boundaries, and quantum--classical infrastructure.
Agents can adapt workflows during execution, shared assets remain subject to their owners' policies, and the integrity of results depends partly on the device's physical operation.
Existing HPC and cloud protections provide a foundation, but securing the workflow requires an architecture that connects these controls and makes their trust dependencies explicit.

This paper presents an integrated security reference architecture grounded in a threat model and requirements informed by the Saltzer--Schroeder principles. It connects agent governance and containment, cross-domain policy enforcement, and hybrid execution assurance through shared identity, attestation, mediation, and provenance mechanisms. Within this architecture, the CDE framework enables stakeholders to negotiate enforceable contracts, verify execution conditions before releasing protected assets, govern their subsequent use, and control disclosure of derived results. Molten Salts++ illustrates how these components compose in a proposed agent-driven, multi-stakeholder scientific workflow.

The architecture identifies required capabilities and trust dependencies while making their unresolved foundations explicit.
Further research is needed on contextual agent authorization, policy composition and disclosure, quantum isolation, confidential-workload governance, and assurance across computation and device control. Verifiable evidence of quantum-system identity and operational state must remain meaningful through calibration, maintenance, and physical intervention.
Such evidence must also have clearly defined limits: attestation and provenance support assessment of execution conditions and derivation without alone establishing computational correctness.

The mapping to the DOE Genesis Mission illustrates the architecture's applicability to federated scientific infrastructure connecting computing facilities, quantum systems, instruments, and contributors across organizations.
Realizing this vision requires non-bypassable mediation, contract-aware orchestration, and interoperable standards for security claims, measurements, and evaluation. These mechanisms and standards should be developed alongside QCSC platforms, before sensitive workloads and cross-organizational dependencies make security boundaries difficult to revise.
\section*{acknowledgments}
The authors would like to thank Patricia Sagmeister for her guidance on standards, Doug Schales for sharing his experience with quantum system security, and Silvio Dragone for encouraging and supporting the IBM Research - Zürich Lab team that collaborated on this effort.

\appendices

\bibliographystyle{IEEEtran}
\interlinepenalty=100
\bibliography{bibliography}

\section{Workflow Patterns}
\label{sec:patterns}

\begin{figure}
    \centering \includegraphics[width=0.98\linewidth]{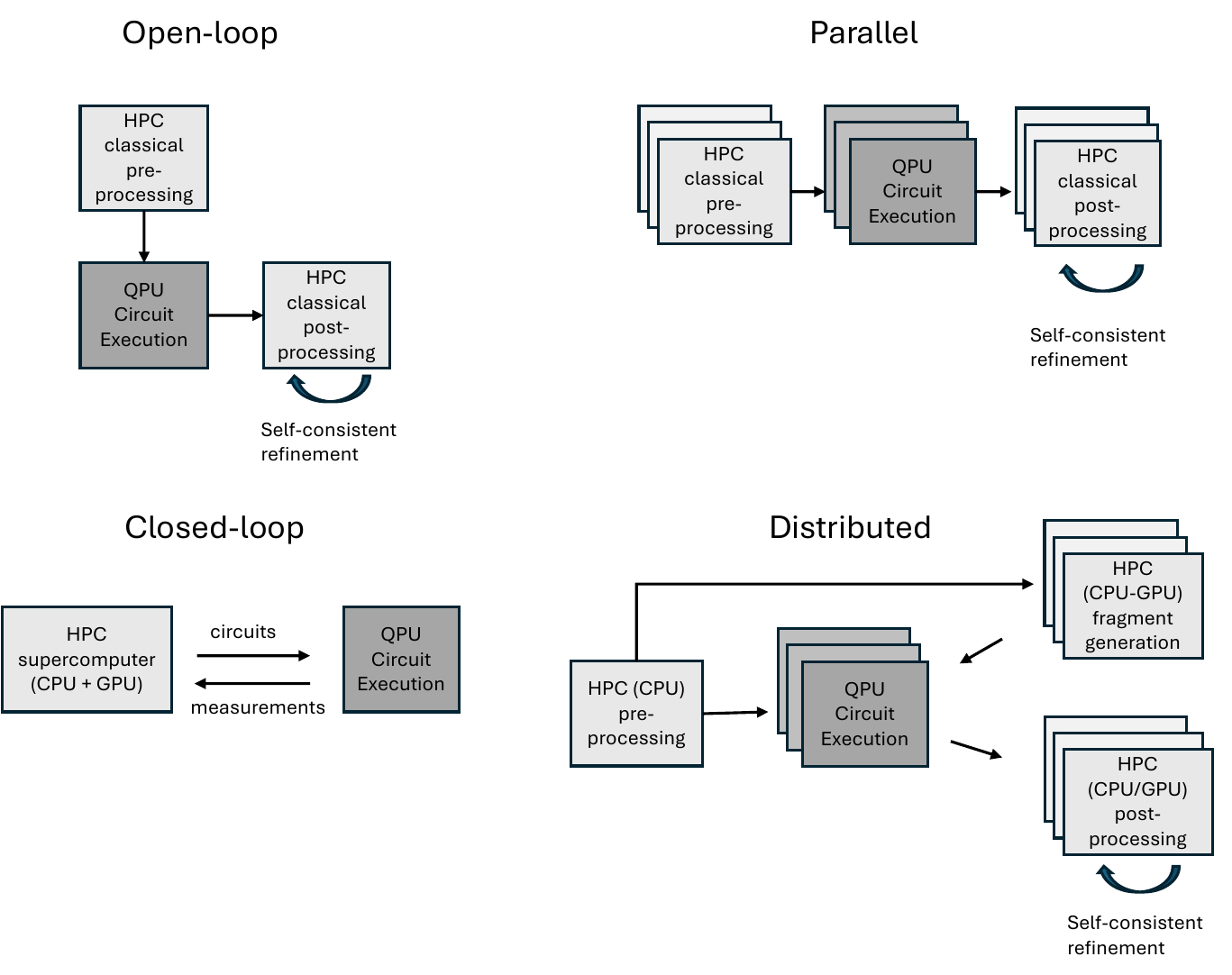}
    \caption{Diagram of the evolving quantum--classical workflows.}
    \label{fig:patterns}
\end{figure}

Figure~\ref{fig:patterns} illustrates the different workflow patterns of emerging quantum--classical workloads. In the open-loop pattern, in which SQD is an exemplar, there is loose coupling between quantum and classical HPC systems. The components in this workflow can be flexibly deployed across distributed or cloud-connected infrastructure without any strict temporal or spatial coupling. The closed-loop pattern adds an iterative feedback loop in which the output of a distinct quantum or classical task refines the input to the other component in the next iteration. This pattern can benefit from temporal and spatial coupling to make the execution more efficient.
In the parallel pattern, multiple open or closed-loop workflows can occur concurrently, as demonstrated in the Molten Salts use case when processing multiple fragments. This pattern can benefit from co-scheduling with tight temporal coupling to increase throughput. The distributed pattern is the most complex in which the previous patterns are realized across administrative domains, e.g., classical HPC component administratively separate from quantum systems. Automated coordination among participating systems is essential to achieving high performance.

\section{A Spectrum of Quantum Advantage}
\label{sec:advantage}
\begin{table*}[tb!]
    \caption{Quantum Advantage Candidates}
    \label{tab:spectrum}
    \begin{tblr}{
        width = \textwidth,
        colspec = {Q[c] X[l] X[l] X[l] X[l]},
        cells = {valign = m},
        row{1} = {c},
        cell{2}{1} = {r=2}{c},
        cell{4}{1} = {r=4}{c},
        cell{8}{1} = {r=2}{c},
        hlines,
        vlines,
    }
        \textbf{Security} & \textbf{Example} & \textbf{Explanation} & \textbf{Utility} & \textbf{Feasibility} \\\hline
        Low & Approximate optimization (QAOA)~\cite{SE24} & Heuristic; no advantage claimed, optimal solutions found classically for comparison & Finance, vehicle routing & Today (40 qubits) \\
        & Iron--sulphur cluster energies~\cite{RMM+25} & Checkable upper bound; classical methods match or beat it & Chemistry of biological cofactors (e.g.\ nitrogen fixation) & Today (77 qubits, with a classical supercomputer) \\
        Medium & Peaked circuits~\cite{GMSS+25,KD26} & Output checkable; heuristic hardness, tested through open classical-simulation challenges & No obvious utility & Today (56 qubits) \\
        & Observable estimation~\cite{LWP+26,BMT+26} & No trusted classical answer to compare against; supported by stability tests and by error bounds that assume an accurate noise model; leading classical methods disagree or stop converging & Physics simulation & Today (56--74 qubits) \\
        & Derivative pricing~\cite{CKMS+21} & Provable near-quadratic speedup over classical Monte Carlo when the model is a black box~\cite{Mon15}; not obvious how to check the answer & Pricing financial derivatives & Not yet: needs fault-tolerant hardware (about 8\,000 error-corrected qubits) \\
        & Encoded random circuit sampling~\cite{randomcircuitsampling} & Hardness under complexity-theoretic conjectures; 95\%-confidence fidelity lower bound of 0.349 from code syndromes, assuming the noise is unchanged by adding the T gates & No obvious utility & Today (76 qubits) \\
        High & Trapdoor claw-free functions~\cite{ZKLN+23,LWK+24} & Standard cryptographic assumptions (learning with errors, factoring) & Certifiable randomness & Today, toy scale only (11 qubits; about 1,600 estimated for a convincing test) \\
        & Factoring (Shor)~\cite{Gid25} & Answer checkable, factoring studied for decades~\cite{DCC:Lenstra00} & Breaks RSA (undesirable) & Not yet: needs fault-tolerant hardware (fewer than 1 million noisy qubits, under a week, for RSA-2048) \\
\end{tblr}
\end{table*}
In this appendix, we discuss how quantum advantage relates to security. Following Lanes et al. \cite{LBC+25}, we say that a computation on quantum hardware achieves quantum advantage if its output can be rigorously validated, and it demonstrates better computational efficiency, lower costs, or higher accuracy than is possible solely using classical computation.
This is a high bar to meet.

\thrust{Quantum advantage claims.} Google's 2019 random-circuit-sampling experiment on Sycamore \cite{AAB+19}, estimated to take 10,000 years classically, was later reproduced at higher fidelity in about 15 hours on 512 GPUs \cite{pan2022solving}.
D-Wave's 2025 claim to simulate spin-glass dynamics beyond the reach of leading classical methods \cite{king2025beyond} remains contested: tensor-network simulations reproduced the dynamics on two- and three-dimensional lattices with modest computational resources \cite{TMFSS25}, though D-Wave states that these do not cover the full scope of its experiments \cite{dwave2026stands}.
Google's October 2025 Quantum Echoes experiment on Willow \cite{GQAI25,mi2025verifiable}, estimated to take about 13,000 times longer to simulate classically, has also been challenged: a December 2026 preprint reports classical predictions for its 65-qubit circuits that agree with the experimental data, in under ten minutes per circuit on 4 CPU threads \cite{BC26}.

Meanwhile, in July 2026, IBM and its partners posted three new candidates run on Heron processors \cite{ivezic2026ibm}:
\begin{itemize}
    \item IBM and UChicago demonstrated a candidate based on doped Clifford sampling: the first version used 70 error-detected ``logical'' qubits on 97 physical qubits, with a certified lower bound on fidelity \cite{randomcircuitsampling}.
    In August, Manabe, Gu and Pan exploited the circuit's structure to compute the exact ideal probabilities of all reported output samples in 37.3 minutes on 256 H100 GPUs \cite{manabe2026classical}; IBM then changed the circuit to close that loophole, and the new experiment, co-authored with Manabe, Gu and Pan, uses 64 qubits encoded in 76 physical qubits \cite{randomcircuitsampling}.

    \item IBM, Qedma, RIKEN and BlueQubit demonstrated a candidate using Floquet Ising dynamics on up to 74 qubits.
    For the longest runs, however, neither the classical nor the quantum results can be fully validated: two classical simulations on the Fugaku supercomputer diverged from each other, and the quantum results depend on a heuristic extrapolation~\cite{LWP+26}.

    \item IBM and Algorithmiq demonstrated a candidate on 56 qubits using the operator Loschmidt echo.
    Classical simulations agree with the device at the two extremes of the settings tested but not in between, so there is no trusted classical answer to compare against. Instead, the authors support their results with a second method that gives guaranteed error bars, provided their model of the device's noise is accurate~\cite{BMT+26}.
\end{itemize}

All three are listed on the Quantum Advantage Tracker, which IBM, Algorithmiq, the Flatiron Institute and BlueQubit launched in November 2025.
The tracker lists them as candidates for community benchmarking, not as adjudicated results \cite{QAT26,gambetta2026quantum}.
These cases bear directly on the workloads in this paper.
The Molten Salts calculation (\Cref{sec:molten-salts}) could be checked classically, because its fragment energies agreed with full configuration interaction \cite{das2026moltensalts}.
Workloads that go beyond that point, towards quantum advantage, will have no classical answer to compare against, and the evidence that a result was computed correctly then becomes part of the claimed result itself.

\thrust{Other dimensions of quantum advantage.} Quantum advantage is not a single milestone. It encompasses a spectrum of demonstrations with different assumptions and trade-offs.
\Cref{tab:spectrum} compares quantum advantage candidates according to how much a reader must take on trust to accept the claim.
We distinguish three dimensions:
\textit{Security:} How convincing is the claim of quantum advantage?
Could a malicious actor spoof quantum advantage?
How much trust is required?
This depends on the assumptions needed, how well-founded and well-studied they are, and whether the claimed advantage can be verified classically.
\textit{Utility:} How useful is the computational task?
Some demonstrations establish a clear computational advantage but offer little practical value, while others may have applications beyond demonstrating quantum capabilities, both desirable and undesirable.
\textit{Feasibility:} How readily can a task be demonstrated with existing quantum hardware?
Some experiments are feasible today, while others require fault-tolerant quantum computers.

The bands in the \textit{Security} column are ordered by how well-founded the belief is that classical methods cannot perform the task.
Within each band, examples also differ in whether a party who does not trust the experimenter can check the result, and this determines how much of the experiment a reader must take on trust.
For a published experiment, readers rely on the authors and on peer review.
On a \acrshort{qcsc} platform, results cross trust boundaries and feed decisions by other stakeholders (\Cref{sec:arch-overview}), and a tenant, an operator, or an intermediary may have reason to present a classical result as a quantum one.
Who must be trusted, and for what, therefore becomes a security question.

\thrust{Low security.}
Low-security examples give no evidence that classical methods could not do as well, and are compared with classical methods only empirically.
Approximate optimization with QAOA~\cite{SE24} addresses combinatorial problems that arise in settings such as finance and vehicle routing; it makes no claim of advantage, and its results depend on machine-learning noise mitigation applied to the device's output.
The iron--sulphur cluster calculation~\cite{RMM+25} studies molecules that act as cofactors in biological processes such as nitrogen fixation and photosynthesis, and it produces an approximate solution that a classical computer can check, giving an upper bound on the energy; in the reported experiment, classical methods gave better energies.
Both run on noisy quantum hardware today.

\thrust{Medium security.}
Medium-security claims add evidence that a reader can examine, but still rest on hardness that is heuristic or proved only in a restricted model, or on trust in parts of the experiment.
Peaked circuits~\cite{GMSS+25,KD26}, run today on trapped-ion hardware, produce an answer that is easy to check, but the belief that classical computers cannot find it is heuristic, and the task has no obvious use beyond the demonstration.
Observable estimation, as in the Qedma and Algorithmiq candidates above~\cite{LWP+26,BMT+26}, studies the behaviour of physical systems in a regime where leading classical simulations stop giving reliable answers, so there is no trusted classical answer to compare against; instead, the results are supported by checking that they stay stable when the device's noise is changed, and by error bounds that hold if the device's noise has been modelled accurately.
Encoded random circuit sampling~\cite{randomcircuitsampling}, the IBM and UChicago candidate above, has a hardness argument based on complexity-theoretic conjectures, together with a certified lower bound on how accurately it was carried out; the bound assumes that the device's errors are the same with and without the extra gates that make the task hard.
These last two examples run on noisy hardware today and depend on error mitigation or error detection, which rest on an assumed model of the device's noise, so a reader must also trust that the noise behaves as assumed and that these steps were carried out as described.
On a shared platform, records of how they were performed can support this trust (\Cref{sec:arch-overview}), but cannot replace it.
Derivative pricing~\cite{CKMS+21} applies quantum Monte Carlo methods to a task of value in finance: when the pricing model is used only as a black box, the quantum algorithm provably needs almost quadratically fewer runs of the model than any classical method~\cite{Mon15,STOC:NayWu99}.
This proof does not rule out classical methods that exploit the structure of a particular model, and it is not obvious how the computed price could be checked other than by repeating the computation or by general-purpose verification protocols with large overheads~\cite{FOCS:Mahadev18a}; the algorithm also needs fault-tolerant hardware.

\thrust{High security.}
High-security examples are protocols whose security is well understood: they place less trust in the experimental setup and the experimenters, and more in the hardness of a specific, publicly stated problem.
In a cryptographic proof of quantumness, a classical verifier generates a fresh problem instance, keeps a secret that lets it check the answer, and accepts only if the device responds correctly; a classical device could pass only by breaking a cryptographic assumption, such as the hardness of learning with errors~\cite{FOCS:BCMVV18} or of factoring~\cite{ZKLN+23}.
The verifier's decision depends only on the device's responses and the verifier's secret, so how the device was calibrated, or how its errors were mitigated, affects only whether it passes the test, not whether a pass can be believed; for example, discarding runs whose outputs are visibly invalid does not weaken the test~\cite{N:KahanamokuMeyerChoVazYao21,ZKLN+23}, provided that runs are discarded only by rules fixed in advance and never according to whether they passed.
Such assumptions are public and well studied~\cite{FOCS:BCMVV18,DCC:Lenstra00,EPRINT:Lenstra17}, and checking a claim against them is easier than auditing an experiment.
Demonstrations on trapped-ion hardware~\cite{ZKLN+23,LWK+24} show that these protocols run today, but not yet that they outperform classical computers: they used 11 qubits, whereas a test as costly to break as as costly to break as a 2020 factoring record is estimated to need about 1,600, and one at cryptographically recommended sizes 2,000--6,200~\cite{ZKLN+23}.
In the first of these, the verifier also ran on the experiment's own classical controller~\cite{ZKLN+23}, an implementation choice rather than a requirement of the protocol.
At scale, their direct use would be to produce certifiably random numbers~\cite{FOCS:BCMVV18}.
Factoring with Shor's algorithm~\cite{Gid25} also has an answer that anyone can check, but it needs fault-tolerant hardware, and it would break the widely used RSA cryptosystem, which is undesirable.

A secure demonstration also has uses beyond the claim itself.
Extensions of cryptographic proofs of quantumness could support certifiable benchmarking of quantum processors, in the role that High-Performance LINPACK~\cite{DLP03} and High-Performance Conjugate Gradients~\cite{DHL16} play for classical machines, but with a score that can be checked by a party who does not trust the operator.
Another use is certified randomness: protocols have been proposed based on cryptographic tests~\cite{FOCS:BCMVV18}, and certified randomness has been demonstrated from sampling experiments checked on classical supercomputers, under the assumption that no practical classical algorithm can fake the sampling test~\cite{LSS+25}.
In the longer term, the same cryptographic ideas give classical verification of general quantum computations~\cite{FOCS:Mahadev18a}, which would allow the results of scientific workloads such as those in \Cref{sec:arch-overview} to carry a certificate that a classical computer can check.

\thrust{Open questions.} Moving from demonstrations to platform services raises questions that these examples leave open, including the cost of practical protocols and how to combine cryptographic evidence with operational evidence when no classical check is available.
These fall under the research agenda's objective of verifiable quantum computing (\Cref{sec:research-agenda-quantum}).

\section{Composing Agent Governance and Enforcement}
\label{sec:agents-and-cdes}

Agent governance and the \gls{cde} framework provide complementary controls over adaptive workloads.
The CDE framework binds code, data, resources, stakeholder policies, and provenance within contract-governed CEUs.
Agent governance constrains how agents exercise delegated authority within those contracts, accounting for their roles, observed behavior, and operational context.
Together, they connect stakeholder obligations to workload decisions and actions.

\subsection{Shared Foundations and Enforcement}
Both rely on authenticated identities, attestation, isolated execution, complete mediation, scoped credentials, revocation, and tamper-evident logs.
The CDE framework reconciles stakeholder policies into signed contracts and verifies execution environments against their requirements.
Agent governance applies additional restrictions based on delegated purpose, action history, and current risk signals.
Reference monitors outside the agents' control enforce these policies and record their decisions.
Missing or invalid evidence blocks actions that depend on it; bypassable enforcement undermines both layers.

Each workload action is bound to an identified CEU context and task-scoped authority.
The contract bounds the authority available to the agent, while governance policies may restrict its exercise further.
Requests outside the authorized scope trigger the lifecycle in Figure~\ref{fig:cde-lifecycle}.
Expanded access requires an updated agreement and verification before execution, through an updated or newly admitted CEU.

\subsection{Joint Controls}

\thrust[0em]{Contract-bound identity and delegation.}
Each security-relevant action must be attributable to a verified agent identity, its authorizing principal, the applicable delegation, and the active CEU.
Delegations specify purpose, scope, and lifetime within the contract's limits.
Revocation of a contract, principal, or grant must invalidate dependent authorizations within a policy-defined interval and prevent further use.

\thrust{Stateful and contextual mediation.}
Reference monitors mediate tool calls, resource access, job dispatch, artifact release, and disclosure.
Contract enforcement and agent governance may share these monitors, combining stakeholder requirements with restrictions based on prior actions, data already accessed, cumulative resource use, and behavioral signals.
Content and artifact checks supplement access control where required.
Assessments of alignment with declared intent inform policy-defined responses; they do not establish semantic correctness.

\thrust{Scoped coordination and delegation.}
An orchestrating agent coordinates workers without acquiring their credentials.
Each worker receives independently verified, task-scoped authority, and messages and results cross mediated interfaces.
Delegated authority cannot exceed the granting principal's authority.
A worker may nevertheless receive additional authority directly from another authorized stakeholder; coordination alone does not entitle its parent to exercise that authority.
Worker interfaces must check both the caller's permission to request an operation and the operation's permitted scope, limiting confused-deputy exposure.

\thrust{Provenance-bound adaptation and disclosure.}
When assets are composed, the CDE framework preserves provenance links and binds applicable handling obligations to generated plans, code, circuits, and results.
Agent governance adds the context needed to assess security-relevant decisions, including the initiating principal, delegation, inputs, tools, and policy outcomes.
These records support subsequent authorization, controlled disclosure, and auditing without assuming access to an agent's internal reasoning.

\thrust{Cross-CEU monitoring and containment.}
Controls within individual CEUs must be supplemented by monitoring across agents and workloads.
Subject to audit-access policies, the platform correlates activity and enforces aggregate limits on resource consumption, job dispatch, tool use, and disclosure.
Signals of coordinated misuse or policy evasion can trigger narrower authority, agent suspension, credential revocation, or termination of affected CEUs.
Containment preserves evidence while protecting other workloads.

\subsection{Deployment Scope}

Co-scientist agents accessing protected stakeholder assets or generating workload artifacts operate within contract-governed CEUs.
Platform and system agents may manage shared infrastructure outside workload CEUs, while relying on the same underlying security mechanisms.
Their management interfaces enforce operator authority and applicable workload restrictions without granting access to tenant assets by default.
When acting under a workload's delegated authority, they must use its authorized context and contribute to its provenance record.
Deployment location therefore does not remove the obligation to enforce contracts and agent-governance policies.
\section{Standards}
\label{sec:standards}
 
NIST is developing security reference architectures for HPC and AI data centers (SP 800-223 and SP 800-239 IPD) and corresponding security guidelines for these systems (SP 800-234, with additional guidance for AI data centers anticipated). These efforts provide a foundation for extending security standards and guidelines to quantum-centric supercomputing systems. Future standardization efforts should address the security requirements specific to QCSC, including agent governance, cross-domain policy enforcement, and hybrid quantum–classical execution assurance. 

Relevant regulatory and policy frameworks, including the EU AI Act, EU Data Boundary, EUCS, GAIA-X, and national sovereign-cloud initiatives, should inform the development of mechanisms for sovereign workload placement and cross-jurisdictional compliance. 

Standardized security attributes, measurement procedures, and verification protocols are essential for establishing interoperable attestation and assurance across quantum and AI systems. Developing these standards should be a priority to enable consistent security assessments, verifiable trust guarantees, and secure interoperability across heterogeneous QCSC infrastructures.

\section{}
\label{sec:acronyms}
\begingroup
\small
\setglossarystyle{alttree}

\renewcommand*{\glstreenamefmt}[1]{\textbf{#1}}
\renewcommand*{\glsgroupskip}{}
\renewcommand*{\glspostdescription}{}

\glsfindwidesttoplevelname[\acronymtype]

\printglossary[
    type=\acronymtype,
    title={Acronyms},
    nonumberlist
]
\endgroup

\end{document}